\documentclass[aps,pra,reprint,amsmath,amssymb,floatfix,longbibliography]{revtex4-2}
\usepackage[T1]{fontenc}
\usepackage{amsthm,booktabs,array,graphicx,bm}
\usepackage{xurl}
\usepackage[hidelinks,breaklinks=true]{hyperref}
\providecommand{\doi}[1]{doi: \href{https://doi.org/#1}{\nolinkurl{#1}}}
\newcounter{lemma}
\newcounter{theorem}
\newcounter{corollary}
\newcounter{proposition}
\begin{document}
\title{Sharp spectral-moment thresholds for generating NPT entanglement\texorpdfstring{\\}{ }in qutrit--qudit systems}
\author{Yukai Song}
\email{yus190@pitt.edu}
\affiliation{Department of Electrical and Computer Engineering, University of Pittsburgh}

\date{16 December 2026}
\begin{abstract}
When can a higher spectral moment certify the generation of negative-partial-transpose (NPT) entanglement if purity is inconclusive? For every $\mathbb C^3\otimes\mathbb C^n$ with $n\ge3$, we determine the maximum third, fourth and fifth moments compatible with positivity of the partial transpose under all global unitaries. Each maximizing spectrum is unique. A single large eigenvalue gives way to a two-level spectrum of ratio two at $n=14,23,38$, respectively, compared with $n=9$ for purity. We show that $n=23$ is the first local dimension where the fifth moment can succeed while all three lower tests fail. From that dimension onward each test certifies NPT generation for separable inputs missed by the other three. A common nine-variable reduction proves the higher-moment thresholds. Given the input eigenbasis and global control, one explicit rearrangement realizes the negativity guarantees. For the ratio-two family, attainment within absolutely separable states uses an external criterion.
\end{abstract}
\maketitle

\section{Introduction}\label{sec:1}
Consider a mixed bipartite state whose eigenvectors can be changed by global unitary control. Does the measured purity alone guarantee that some choice of eigenvectors will give a state with negative partial transpose (NPT)? When the purity falls short of such a guarantee, what can the next three spectral moments tell us?

A state is absolutely positive under partial transpose (APPT) if every global unitary conjugate has positive semidefinite partial transpose. Its spectrum precludes NPT generation. Write $m_p(\rho)=\operatorname{Tr}(\rho^p)$ and denote the largest APPT value by $M_p(n)$ on $\mathbb C^3\otimes\mathbb C^n$. Every input with $m_p>M_p(n)$ admits an NPT-producing global unitary. An APPT maximizer rules out any lower universal cutoff. A value below the cutoff can leave the question open.

For purity, $m_2$, Tran \citep[Theorem A]{tranqutrit2026} determined the sharp threshold and its unique maximizing spectrum for all $n\ge3$. We determine $M_3,M_4,M_5$ and every equality case. The choice of moment changes what one can certify. For example, in $3\otimes23$ the state diagonal in a product basis with weights $(601,200^{68})/14201$ lies strictly below the purity, third- and fourth-moment thresholds. Its fifth moment alone certifies that a global unitary can generate NPT entanglement. Conversely, each lower order can succeed when the fifth fails. This is the smallest local dimension where a fifth-moment violation can escape the three lower tests. The four tests remain complementary for every $n\ge23$.

These tests use moments of the input itself. In principle one can estimate $m_p$ by a cyclic permutation on $p$ identical copies \citep{ekert2002}. Indeed, for the cyclic shift $V_p$, $\operatorname{Tr}(V_p\rho^{\otimes p})=\sum_i\lambda_i^p$ in an eigenbasis, since only strings with all indices equal contribute to the trace. This differs from criteria using moments after an operator map and a choice of global unitary \citep{mallick2026}. We give exact thresholds without assuming a particular measurement precision.

The proof treats the three higher moments together. Only the first three and last six eigenvalues enter the spectral inequalities. Passing to consecutive gaps collapses the middle positions to one variable and one integer multiplicity. On every generating ray the normalization and each integer-moment numerator are affine in that multiplicity and the dimension. The resulting cones have nine variables for all $n$. A single target eigenbasis realizes the guarantees, although implementing the corresponding global unitary still requires the input eigenbasis.

\subsection{Relation to earlier and recent work}
Hildebrand characterized APPT spectra by linear matrix inequalities \citep{hildebrand2007}. Ahiable, Kothakonda and Winter (AKW) gave a permutation formulation \citep[Theorem 4.1]{akw2026}. Johnston proved the equivalence of APPT and absolute separability (AS) for qubit--qudit systems \citep{johnston2013}. For two qutrits, Song and Chen identified $(3,1^8)/11$ and reported numerical evidence for its purity optimum \citep[Corollary 16(i) and subsequent discussion]{songchen2025}. Dung and Khoi considered the corresponding enclosing-ball problem and reported higher-dimensional numerical results \citep{dung2025}. Chen and Klco obtained the two-qutrit APPT bound $17/121$ \citep[Theorem II.6]{chenklco2026}.

Both families of maximizing spectra already occur among the vertices of AKW's inner polytope \citep[Eq.~(40) and Theorem 6.2]{akw2026}. In particular, their two-level candidates include the full range of multiplicities used below. Feasibility gives lower bounds on maxima. The task is to exclude every competing APPT spectrum and determine which multiplicity wins.

AKW's inscribed polytope gives the two purity candidates and their predicted maximum \citep[Corollary 6.4 and Conjecture 6.7]{akw2026}. Following earlier bounds \citep{tranearly2026,tran2026}, Tran proved the qutrit--qudit result for both AS and APPT, including the maximizing orbits \citep[Theorem A]{tranqutrit2026}. Tran uses three tests of one Hildebrand matrix, including the direction $(\sqrt{5},2,1)$. His Eq.~(4.1) gives the enclosing radius. His Lemma~4.1 and Corollary~4.2 bound the least partial-transpose eigenvalue attainable by global control and imply the same purity-only negativity guarantee used below. We exhibit a particular rearrangement and five rational witness directions. The first four also treat the higher moments.

The trureturing formalization \citep[PR 13834, merged 7 October 2026]{trureturing2026} already proves the purity maximum and its attainment for all $n$. Its large-dimension proof already groups spectral gaps into nine positions. Here we use four specified inequalities on these positions for higher powers and prove sharpness and uniqueness by comparing the resulting generators. The target basis below gives a common operational interpretation of the different optima.

Tran also found counterexamples to the general AKW purity conjecture for $m\ge10$ and $n\in\{4m-2,4m\}$ \citep[Theorem B]{trangeneral2026}. We restrict the smaller dimension to three. Other related results concern three-value extreme spectra \citep{wang2026}, spectral criteria in higher local dimensions \citep{xiongsze2026}, and separability of multiqubit marginals \citep{rico2026}.

In particular, Tran \citep[Theorem C]{trangeneral2026} shows that the entire inner polytope is absolutely separable. Section~\ref{sec:as} applies this external result to the higher moments. Other sufficient criteria include inverse positive-map constructions \citep{abellanet2025}. For the purity benchmark, we give a direct first-branch decomposition consistent with random robustness \citep{vidaltarrach1999}. Our alternative argument for the second purity branch uses only the strict interior of the inclusive criterion of Kondra et al. \citep[Theorem 1]{kondra2026}. Their purity bound for completely absolutely separable (CAS) states already contains $3/(8n)$ \citep[Lemma 4]{kondra2026}. Our APPT results require neither AS criterion.

Section~\ref{sec:3} states the sharp thresholds. Section~\ref{sec:7} constructs the operation and Section~\ref{sec:moments} compares the four tests. Sections~\ref{sec:2}--\ref{sec:moments-proof} give the spectral proofs. Section~\ref{sec:as} treats absolute separability separately.

\section{Sharp spectral-moment thresholds}\label{sec:3}
Let $d=3n$ and let $\lambda_1\ge\cdots\ge\lambda_d\ge0$ be the eigenvalues of a density matrix, with $\sum_i\lambda_i=1$. Write $P(\rho)=\operatorname{Tr}(\rho^2)=P(\lambda)=\sum_i\lambda_i^2$. The superscript $\Gamma$ denotes partial transpose on the second tensor factor. Define
\[
M(n):=\begin{cases}(3n+8)/(3n+2)^2,&3\le n\le8,\\3/(8n),&n\ge9,\end{cases}
\]
\[
\lambda^*(n):=\begin{cases}(3,1^{3n-1})/(3n+2),&3\le n\le8,\\((1/(2n))^n,(1/(4n))^{2n}),&n\ge9.\end{cases}
\]
Thus $M(n)$ is our formula for $M_2(n)$. Exponents on spectral entries denote multiplicities.

\refstepcounter{theorem}\label{thm:1}\textbf{Theorem \thetheorem{} (purity benchmark of Tran \citep[Theorem A]{tranqutrit2026}).} For every integer $n\ge3$,

\[
\max_{\rho\in\mathrm{APPT}_{3,n}}\operatorname{Tr}(\rho^2)=M(n).
\]
The unique maximizing ordered spectrum is $\lambda^*(n)$, so the maximizing density matrices form the orbit $\{U\operatorname{diag}(\lambda^*(n))U^*:U\in U(3n)\}$.

\refstepcounter{theorem}\label{thm:moments}\textbf{Theorem \thetheorem{} (third, fourth and fifth moments).}
For $p\in\{3,4,5\}$ and $n\ge3$, set
\[
 A_p=\frac{d+3^p-1}{(d+2)^p},\qquad
 F_p(k)=\frac{d+(2^p-1)k}{(d+k)^p}.
\]
Then
\[
 M_p(n)=\max\bigl\{A_p,\ \max_{3\le k\le d-6}F_p(k)\bigr\},
\]
where $k$ ranges over integers. Define $n_3=14$, $n_4=23$ and $n_5=38$. For $n<n_p$ the unique maximizing ordered spectrum is $(3,1^{d-1})/(d+2)$. For $n\ge n_p$ it is
\[
 \lambda^{(k)}=\frac{(2^k,1^{d-k})}{d+k}
\]
for the unique maximizing multiplicity $k$. Here $2^k$ in a spectral list means $k$ entries equal to two. Each set of maximizing states is a single unitary orbit.

For $n\ge n_p$, it suffices to compare the two integers bracketing the continuous optimum given in Section~\ref{sec:moments}. Section~\ref{sec:moments-proof} rules out all competitors using the 56 generators in Supplement S2. The minimum R\'enyi entropy of order $p$ on APPT states is $\log M_p(n)/(1-p)$. For any of the four orders, exceeding the corresponding threshold guarantees a global unitary that produces NPT entanglement. The equality cases make each cutoff sharp.

\subsection{The purity benchmark} Theorem~\ref{thm:1} gives the implication
\[
\begin{gathered}
P(\rho)>M(n)\quad\Longrightarrow\\
\exists\, U\in U(3n):\ (U\rho U^*)^\Gamma\nsucceq0.
\end{gathered}
\]
Otherwise every conjugate would be PPT, contradicting the bound. Conversely an APPT state with spectrum $\lambda^*(n)$ attains the cutoff. The strict inequality matters. The unitary may depend on the input and a state below the cutoff can still admit NPT generation.

\begin{figure*}[t]\centering
\includegraphics[width=.72\textwidth]{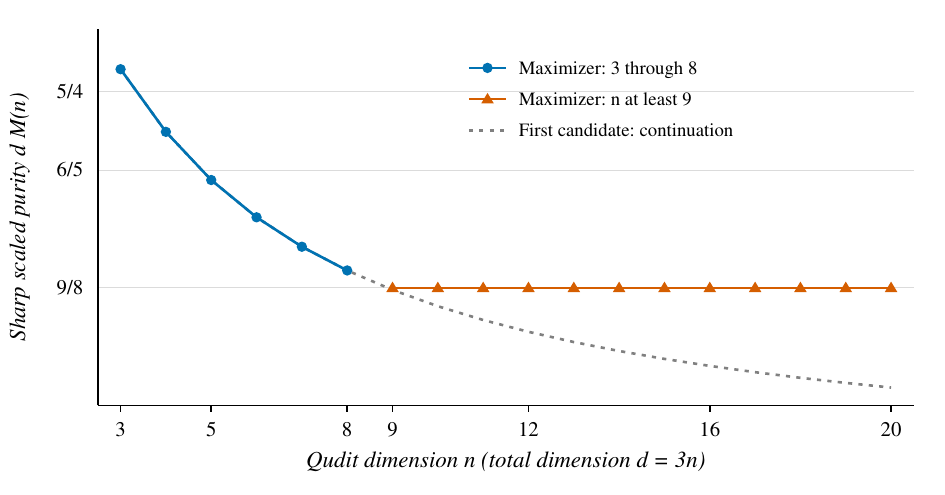}
\caption{The normalized purity threshold $dM(n)$ for $d=3n$ \citep{tranqutrit2026}. Circles represent one distinguished eigenvalue for $3\le n\le8$ and triangles the two-level spectrum with multiplicity $n$ for its larger entry for $n\ge9$. The dotted continuation follows the former candidate after the change of optimum. Joining lines guide the eye between integer dimensions. Above the envelope, Proposition~\ref{prop:2} guarantees NPT generation.}
\label{fig:purity}\end{figure*}

For $n\ge9$, $M(n)=9/(8d)$. Thus purity greater than $9/8$ times that of the maximally mixed state suffices. This factor is sharp, with no restriction on rank or spectral multiplicities. Figure~\ref{fig:purity} shows both regimes.

\subsection{Distance from the maximally mixed state}
Since $\|\rho-I_d/d\|_2^2=P(\rho)-1/d$, the smallest Hilbert--Schmidt ball centered at $I_d/d$ containing every APPT state has squared radius \citep[Eq.~(4.1)]{tranqutrit2026}

\[
R_n^2=M(n)-\frac1d=\begin{cases}\dfrac{4(d-1)}{d(d+2)^2},&3\le n\le8,\\\dfrac1{8d},&n\ge9.\end{cases}
\]
The APPT states touching this sphere form the orbit in Theorem~\ref{thm:1}. Membership in the ball does not imply APPT.

\section{Explicit generation and quantitative witnesses}\label{sec:7}
To turn the scalar guarantee into an operation, write the input as $\rho=Q\operatorname{diag}(\lambda)Q^*$. The target eigenbasis $B_d$ below is fixed once $d$ and the eigenvalue ordering are chosen. Applying $U=B_dQ^*$ produces $\sigma=B_d\operatorname{diag}(\lambda)B_d^*$. Thus the construction requires the input eigenbasis and global control, even though one input moment can certify existence.

Use the five vectors
\[
\mathcal V=((1,1,0),(1,1,1),(2,1,0),(2,2,1),(3,3,1)).
\]
For $v=(a,b,c)$, define the spectral functional
\[
\begin{aligned}
h_v(\lambda)={}&a^2\lambda_d+b^2\lambda_{d-2}+c^2\lambda_{d-5}\\
&+ab(\lambda_{d-1}-\lambda_1)+ac(\lambda_{d-3}-\lambda_2)\\
&+bc(\lambda_{d-4}-\lambda_3).
\end{aligned}
\]
These are $h_v(\lambda)=v^TL_1(\lambda)v/2$, with the matrix $L_1$ displayed in Section~\ref{sec:2}. Denote by $K_q(d)$ the ordered trace-one simplex satisfying $h_v\ge0$ for the first $q$ vectors. The proof in Section~\ref{sec:proof} establishes $\max_{K_5(d)}P=M(n)$; here we first explain its operational consequences.

The spectral rearrangement follows Hildebrand's construction \citep{hildebrand2007}. The point here is that five prescribed directions in one target basis suffice and give a quantitative guarantee. Section~\ref{sec:moments} uses the same basis for the higher moments.

\refstepcounter{proposition}\label{prop:2}\textbf{Proposition \theproposition{} (one spectral rearrangement and five witnesses).} There is a fixed orthonormal basis $B_d$ of $\mathbb C^3\otimes\mathbb C^n$ such that, for every ordered spectrum $\lambda$ with $P(\lambda)>M(n)$, the state $\sigma=B_d\operatorname{diag}(\lambda)B_d^*$ is non-PPT. Its negative partial transpose is detected by at least one of the five vectors $v\in\mathcal V$ defined above. Define

\[
\widehat b_v=\frac{\sum_{i=1}^3v_i|ii\rangle}{\sqrt{\sum_i v_i^2}},\qquad W_v=(|\widehat b_v\rangle\langle\widehat b_v|)^\Gamma.
\]
The exact witness expectations and a lower bound on the negativity are

\[
\begin{gathered}
\operatorname{Tr}(W_v\sigma)=\frac{h_v(\lambda)}{\|v\|^2},\\
\mathcal N(\sigma):=\frac{\|\sigma^\Gamma\|_1-1}{2}\ge\eta(\lambda),\\
\eta(\lambda):=\max_{v\in\mathcal V}\left[-\frac{h_v(\lambda)}{\|v\|^2}\right]_+.
\end{gathered}
\]
Here $[x]_+=\max\{x,0\}$. This particular $\sigma$ achieves the following guarantee, whose right side also follows for optimal global control from Tran \citep[Corollary 4.2]{tranqutrit2026}.

\[
\mathcal N(\sigma)\ge\frac1d\left[\sqrt{\frac{dP(\lambda)-1}{dM(n)-1}}-1\right]_+.
\]
\textbf{Proof.} Use one-based product-basis indices and put $|s_{ij}\rangle=(|ij\rangle+|ji\rangle)/\sqrt2$, $|a_{ij}\rangle=(|ij\rangle-|ji\rangle)/\sqrt2$ for $1\le i<j\le3$. Table~\ref{tab:basis} assigns the eigenvalues to columns of $B_d$.

\begingroup\footnotesize\setlength{\tabcolsep}{3pt}\renewcommand{\arraystretch}{1.22}
\begin{table*}[t]
\centering\caption{\label{tab:basis}The common target basis $B_d$ for all four tests. The final row is empty at $n=3$.}
\begin{tabular}{p{0.45\linewidth}p{0.45\linewidth}}
\toprule
\textbf{Eigenvalues} & \textbf{Assigned orthonormal eigenvectors}\\\midrule

$\lambda_1,\lambda_2,\lambda_3$ & $\lvert a_{12}\rangle,\lvert a_{13}\rangle,\lvert a_{23}\rangle$\\
$\lambda_d,\lambda_{d-1},\lambda_{d-2}$ & $\lvert11\rangle,\lvert s_{12}\rangle,\lvert22\rangle$\\
$\lambda_{d-3},\lambda_{d-4},\lambda_{d-5}$ & $\lvert s_{13}\rangle,\lvert s_{23}\rangle,\lvert33\rangle$\\
$\lambda_4,\ldots,\lambda_{d-6}$ & $\lvert ij\rangle$ with $1\le i\le3$, $4\le j\le n$, in lexicographic order\\
\bottomrule\end{tabular}
\end{table*}
\endgroup
These $d$ vectors are orthonormal. Partial transposition sends $|ij\rangle\langle ji|$ to $|ii\rangle\langle jj|$, so the compression of $\sigma^\Gamma$ to $\operatorname{span}\{|11\rangle,|22\rangle,|33\rangle\}$ equals $L_1(\lambda)/2$. This proves the witness identity. Every separable state has nonnegative expectation against $W_v$ because the partial transpose of a product state is PSD.

Section~\ref{sec:proof} shows $\max_{K_5(d)}P=M(n)$. If $P(\lambda)>M(n)$, at least one of its five inequalities is violated. The displayed compression then has a negative expectation, proving non-PPT. For any trace-one Hermitian matrix the trace of its negative part bounds the magnitude of each negative unit-vector expectation. Applying this to $\sigma^\Gamma$ gives $\mathcal N(\sigma)\ge\eta$.

For the purity-only bound put $t=d\eta$ and $\widetilde\lambda=(\lambda+t\mathbf1/d)/(1+t)$. This is an ordered nonnegative trace-one spectrum. Since $h_v(\mathbf1/d)=\|v\|^2/d$, the definition of $\eta$ implies $h_v(\widetilde\lambda)\ge0$ for all five vectors. Hence $\widetilde\lambda\in K_5(d)$ and

\[
\frac1d+\frac{P(\lambda)-1/d}{(1+d\eta)^2}=P(\widetilde\lambda)\le M(n).
\]
Solving this inequality, with $\eta\ge0$ and $M(n)>1/d$, proves the stated lower bound. For an arbitrary input $\rho=Q\operatorname{diag}(\lambda)Q^*$, the required global unitary is $U=B_dQ^*$. Thus $B_d$ is fixed by the dimension and eigenvalue ordering, while the applied $U$ depends on the input eigenbasis. $\square$

The above-threshold part of the equality range in Tran \citep[Corollary 4.2]{tranqutrit2026} is realized by this basis along the feasible radial extensions $\lambda(\tau)=\mathbf1/d+\tau(\lambda^*-\mathbf1/d)$, $1\le\tau\le(1-db)^{-1}$, where $b$ is the least entry of $\lambda^*$. Indeed $P(\lambda(\tau))=1/d+\tau^2(M(n)-1/d)$ and the active kernel witness gives $\eta=(\tau-1)/d$. At $\tau=1$ the rearranged target partial transpose has one zero eigenvalue and all its positive eigenvalues at least $b$; on this ray only that zero eigenvalue becomes negative, so the negativity is exactly $\eta$. This proves sharpness near the threshold without asserting uniform accuracy far from it. For pure inputs the actual rearranged negativity remains $1/2$ in every dimension, while the purity-only bound for $d\ge27$ is $(\sqrt{8d-8}-1)/d$, tending to zero. It lies between $497/1000$ and $1/2$ at $d=27$, and between $159/1000$ and $4/25$ at $d=300$. Away from the threshold the spectrum-dependent $\eta(\lambda)$ can therefore be substantially more informative.

The example $\lambda=(6,3,2^{22})/53$ in dimension $3\otimes8$ has purity $133/2809>8/169$. Its five normalized witness expectations are respectively $0$, $1/159$, $2/265$, $0$, and $-1/1007$. The last witness therefore certifies $\mathcal N(\sigma)\ge1/1007$, while the other four miss this example. For a pure two-qutrit input the rearranged state is $|a_{12}\rangle\langle a_{12}|$ and the purity-only lower bound is exactly $1/2$, equal to its negativity. Below the threshold some spectra remain activatable; neither the purity test nor these five witnesses replace the full two-matrix APPT criterion.

\section{When do different moments certify NPT generation?}\label{sec:moments}
The proof of Theorem~\ref{thm:moments} establishes the same maximum on the larger polytope $K_4(d)$, hence also on $K_5(d)$ and the single-matrix set $\Lambda_1(d)$ of Section~\ref{sec:2}. If $m_p(\rho)>M_p(n)$ for $p=3,4$ or $5$, the spectrum violates one of the first four cuts. Proposition~\ref{prop:2} therefore supplies the same target basis and a negative witness expectation, even when the purity test is inconclusive.

\subsection{How much negativity does a moment guarantee?}
For $p=2,3,4,5$ put $u_p=d^{1-p}$, the moment of $I_d/d$. The rearranged state of Proposition~\ref{prop:2} satisfies
\begin{equation*}\tag{N}\label{eq:momentneg}
 \mathcal N(\sigma)\ge
 \frac1d\left[\left(\frac{m_p-u_p}{M_p(n)-u_p}\right)^{1/p}-1\right]_+ .
\end{equation*}
For $p=2$ this recovers the purity guarantee. At higher orders the right side can be positive when the purity bound vanishes.

\textbf{Optimal control and a specified operation.} With $\max_U\mathcal N(U\rho U^*)$ on the left, Eq.~\eqref{eq:momentneg} follows directly from Tran \citep[Lemma~4.1]{tranqutrit2026} and the moment maxima of Theorems~\ref{thm:1} and~\ref{thm:moments}. Indeed, when $m_p>M_p(n)$, the minimum $q$ of $\lambda_{\min}((U\rho U^*)^\Gamma)$ over $U$ is negative. Tran's lemma gives an APPT state $(\rho-qI_d)/(1-dq)$. Taking $s=-q$ in the calculation below proves the bound since a minimizing unitary yields negativity at least $-q$. Here we show that the same guarantee holds for the particular $B_d$ of Proposition~\ref{prop:2}, without optimizing the unitary.

For this construction set $s=\eta(\lambda)$ and $m_0=d$. The spectrum with entries $(\lambda_i+s)/(1+ds)$ belongs to $K_5(d)$ by Proposition~\ref{prop:2}. Both theorems bound its moments. Hence
\[
 \sum_{j=0}^p \binom{p}{j}s^{p-j}m_j
 \le (1+ds)^p M_p(n).
\]
By convexity $m_j\ge d^{1-j}$ for $1\le j<p$. Substituting these lower bounds leaves
\[
 m_p-u_p\le (1+ds)^p(M_p(n)-u_p).
\]
The denominator in Eq.~\eqref{eq:momentneg} is positive since the maximizing spectrum is nonuniform. Now use $\mathcal N(\sigma)\ge s$. With all moments through order $p$ one can retain the original polynomial inequality. For $m_p>M_p(n)$ the smallest nonnegative shift satisfying it is a lower bound on $\mathcal N(\sigma)$, as illustrated in Supplement S6.3. We claim sharp cutoffs for activation, without asserting optimality of the higher-order single-moment negativity bounds.

\subsection{Four separable inputs}
Take states diagonal in a product basis, with spectra
\[
 \lambda_{k,r}=\frac{(r^{\times k},1^{\times(d-k)})}{kr+d-k},\qquad
 m_p=\frac{kr^p+d-k}{(kr+d-k)^p}.
\]
At $n=23$ the maximizing pairs $(k,r)$ in increasing order of $p$ are $(23,2),(20,2),(17,2),(1,3)$. Raising each ratio by $1/200$ gives Table~\ref{tab:selective}. A negative sign leaves activation undecided by that test. The step depends on dimension. At $n=24$ the same increase from the fourth-order optimum $(18,2)$ also violates the third-order bound.

\begin{table}[tb]
\caption{\label{tab:selective}Four inputs in $3\otimes23$. Signs compare the input moments with the sharp thresholds, $\Delta_p=m_p-M_p(23)$. The final column gives $\operatorname{Tr}(W_v\sigma)$ after rearrangement. Exact comparisons appear in Supplement S6.}
\centering\small\setlength{\tabcolsep}{3.7pt}
\begin{tabular}{r c c c c c c c}
\toprule
$k$ & $r$ & $\Delta_2$ & $\Delta_3$ & $\Delta_4$ & $\Delta_5$ & $v$ & Expectation\\
\midrule
23 & $401/200$ & $+$ & $-$ & $-$ & $-$ & $(1,1,1)$ & $-1/18423$\\
20 & $401/200$ & $-$ & $+$ & $-$ & $-$ & $(1,1,1)$ & $-1/17820$\\
17 & $401/200$ & $-$ & $-$ & $+$ & $-$ & $(1,1,1)$ & $-1/17217$\\
1  & $601/200$ & $-$ & $-$ & $-$ & $+$ & $(1,1,0)$ & $-1/28402$\\
\bottomrule
\end{tabular}
\end{table}

\subsection{Different measures select different spectra}
\begin{figure*}[t]\centering
\includegraphics[width=.95\textwidth]{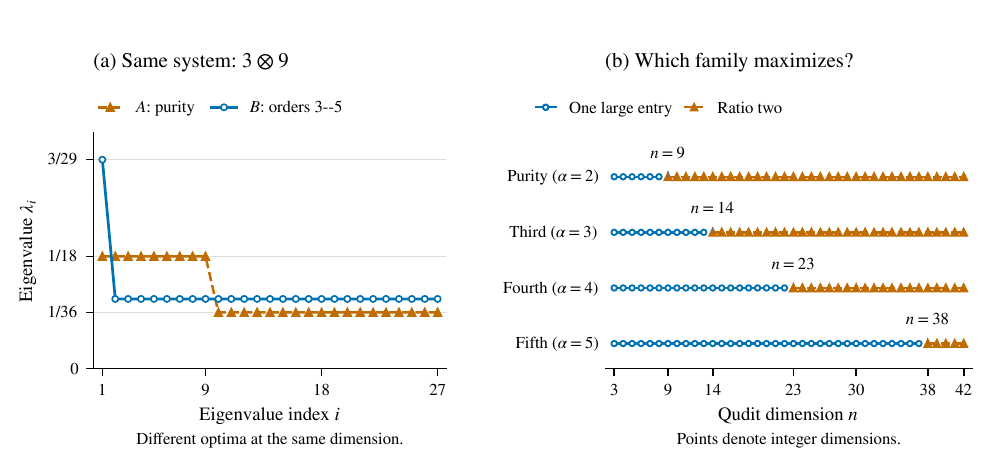}
\caption{(a) At $n=9$, purity selects $\lambda_A$ (triangles) and orders three through five select $\lambda_B$ (circles). The larger leading eigenvalue of $\lambda_B$ does not imply larger purity. (b) The single distinguished eigenvalue (circles) gives way to the ratio-two family (triangles) at $n=9,14,23,38$ for orders two through five, respectively. The multiplicity in the second family also depends on the order. Only the marked integer dimensions are relevant. Lines guide the eye. Both figures use exact rational data and AI-assisted plotting code.}
\label{fig:moments}\end{figure*}

At $n=9$ the purity maximizer $\lambda_A=((1/18)^9,(1/36)^{18})$ and the common higher-moment maximizer $\lambda_B=(3,1^{26})/29$ coexist in the same system. The largest eigenvalue is greater for $\lambda_B$, whereas the sum of the first nine is greater for $\lambda_A$. Figure~\ref{fig:moments} shows how the switch between the two families depends on the chosen power.

In the family below, $J_3=\mathbf1\mathbf1^T$ is the all-ones matrix.

\textbf{Remark (one ray, a family of APPT spectra).} Ray 22 of Supplement S2, $z=(0,0,1,0,0,0,0,0,1)$, places unit gaps at $k$ and $d$. It yields
\[
\lambda^{(k)}=((2b)^k,b^{d-k}),\qquad b=(d+k)^{-1},\quad 3\le k\le d-6.
\]
Every member is APPT: its first three entries are $2b$ and its last six are $b$, so both matrices equal $b(3I_3-J_3)$. For any real $\alpha>1$ its moment is
\[
F_\alpha(k)=\frac{d+(2^\alpha-1)k}{(d+k)^\alpha},\qquad
k_*(\alpha)=\frac{2^\alpha-1-\alpha}{(2^\alpha-1)(\alpha-1)}d.
\]
The second formula is the unconstrained continuous maximizer. On the allowed integer interval one must clip it to $[3,d-6]$ and compare the neighboring integers; it need not itself be admissible. The ratios $k_*/d$ at $\alpha=2,3,4,5,6$ are $1/3,2/7,11/45,13/62,19/105$. In particular $\alpha=2$ selects $k=n$, the second branch of Theorem~\ref{thm:1} whenever it is globally maximizing.

The continuous ratio decreases strictly with $\alpha>1$. Indeed put $t=\alpha-1>0$ and $L=\log2>2/3$. The sign of its derivative is the opposite of
\[
\begin{aligned}
&2e^{Lt}+e^{-Lt}-3-L(t+t^2)\\
&\quad=L(3L/2-1)t^2+\sum_{j\ge3}\frac{(2+(-1)^j)L^j}{j!}t^j>0.
\end{aligned}
\]
Here $L>2/3$ follows from $\log2=2\sum_{r\ge0}(1/3)^{2r+1}/(2r+1)$. For orders two through five the changes occur at $n=9,14,23,38$, respectively. We make no claim about the global optimum for orders above five.

\subsection{The first dimension with four complementary tests}
\textbf{Consequence.} The least $n\ge3$ at which the fifth moment can exceed its threshold while the other three do not is $23$. For each $n\ge23$ and each $p\in\{2,3,4,5\}$, some separable input satisfies $m_p>M_p(n)$ and $m_q<M_q(n)$ for all three other orders.

\textbf{Proof.} For $3\le n\le22$, the fourth and fifth optima both have one distinguished eigenvalue. Sharing a maximizer alone would not prove redundancy. What matters is the sharp comparison between moments of an arbitrary probability vector \citep[Lemma~1 and Theorem~1, Eq.~(246)]{sakai2016}. In the present case,
\[
 m_4\le\frac{d+80}{(d+2)^4}
 \quad\Longrightarrow\quad
 m_5\le\frac{d+242}{(d+2)^5}.
\]
These are precisely $M_4(n)$ and $M_5(n)$ in this range. Supplement S6.4 gives a direct polynomial proof. At $n=23$ the fourth-order optimum changes family and the last row of Table~\ref{tab:selective} proves strict separation.

For each $n\ge23$ the four APPT optimizers are distinct. When $d\ge69$, the four continuous optima $k_*(p)$ are interior to $[3,d-6]$. Consecutive ones differ by at least
\[
 69\left(\frac{11}{45}-\frac{13}{62}\right)
 =\frac{2231}{930}>2 .
\]
Thus their neighboring integer sets are disjoint. For $23\le n<38$ the fifth moment instead selects the single distinguished entry, which also differs from the other three optima.

Start at the optimizer of order $p$. By uniqueness, every other moment lies strictly below its maximum there. Keep $k$ fixed and increase $r$ slightly. For $r>1$,
\[
 \frac{\partial m_p}{\partial r}
 =\frac{p k(d-k)(r^{p-1}-1)}{(kr+d-k)^{p+1}}>0 .
\]
Continuity preserves the three strict gaps for a sufficiently small increase. Placing the resulting spectrum on a product basis gives a separable input, as claimed. $\square$

\textbf{How large is the fifth-moment advantage?} Write $\Delta_5=m_5-M_5(23)$. In the last row of Table~\ref{tab:selective}, $617/10^5 < \Delta_5/M_5(23)<618/10^5$. Under $m_j\le M_j(23)$ for $j=2,3,4$, the largest relative excess lies between $1879/10^5$ and $1880/10^5$. It occurs at the fourth-moment cutoff and corresponds to an absolute excess $3240/10^{12}<\Delta_5^{\max}<3241/10^{12}$ (Supplement S6.4).

An estimate $\widehat m_5$ with absolute error at most $\delta$ certifies NPT generation if $\widehat m_5-\delta>M_5(23)$. For an estimate centered on the last tabulated value, this test succeeds when $\delta<\Delta_5$, where $1065/10^{12}<\Delta_5<1066/10^{12}$.

\section{Spectral criterion and exact conventions}\label{sec:2}
Recall $d=3n$ and let $\lambda_1\ge\cdots\ge\lambda_d\ge0$, $\sum_i\lambda_i=1$. Set $P(\lambda)=\sum_i\lambda_i^2$. Repeated entries are allowed and zero is permitted. With partial transpose on the second tensor factor, APPT means $(U\rho U^*)^\Gamma\succeq0$ for every $U\in U(d)$.

The choice of transposed factor leaves the APPT set unchanged since $\rho^{T_A}=(\rho^{T_B})^T$ and ordinary transposition preserves the spectrum and positive semidefiniteness.

\begin{samepage}
Hildebrand's qutrit specialization \citep[preprint, Corollary 4 and Eq.~(5)]{hildebrand2007} gives APPT exactly when both of the following inequalities hold.

\[
L_1(\lambda)=\begin{pmatrix}2\lambda_d&\lambda_{d-1}-\lambda_1&\lambda_{d-3}-\lambda_2\\\lambda_{d-1}-\lambda_1&2\lambda_{d-2}&\lambda_{d-4}-\lambda_3\\\lambda_{d-3}-\lambda_2&\lambda_{d-4}-\lambda_3&2\lambda_{d-5}\end{pmatrix}\succeq0,
\]
\[
L_2(\lambda)=\begin{pmatrix}2\lambda_d&\lambda_{d-1}-\lambda_1&\lambda_{d-2}-\lambda_2\\\lambda_{d-1}-\lambda_1&2\lambda_{d-3}&\lambda_{d-4}-\lambda_3\\\lambda_{d-2}-\lambda_2&\lambda_{d-4}-\lambda_3&2\lambda_{d-5}\end{pmatrix}\succeq0.
\]
\end{samepage}
The matrices exchange $\lambda_{d-3}$ and $\lambda_{d-2}$ at the corners and middle diagonal. Both matter for membership, whereas the upper bounds below use only $L_1$.

\textbf{Remark (closure).} Corollary~4 includes singular positive semidefinite operators. Alternatively, APPT is the intersection of closed convex sets defined by the unitary tests and contains $I_d/d$. Mixing an APPT state with a fraction $\epsilon>0$ of $I_d/d$ gives a full-rank APPT state for $0<\epsilon\le1$. Its first matrix is $(1-\epsilon)L_1(\lambda)+(2\epsilon/d)I_3$ and its second is $(1-\epsilon)L_2(\lambda)+(2\epsilon/d)I_3$. Taking $\epsilon\downarrow0$ preserves both inequalities. All maximizing spectra in Theorems~1 and~2 are strictly positive.

\refstepcounter{lemma}\label{lem:1}\textbf{Lemma \thelemma{} (the two orderings).} The product-domination partial order on $S_+=\{(i,j):1\le i\le j\le3\}$ has exactly two linear extensions, both realizable by strictly decreasing positive triples.

\textbf{Proof.} For $x_1>x_2>x_3>0$ the products are ordered as $x_1^2>x_1x_2>\{x_2^2,x_1x_3\}>x_2x_3>x_3^2$; only the displayed middle pair is incomparable. The two orders are realized by $(4,3,1)$ and $(4,2,3/2)$. The order on $S_-=\{(i,j):1\le i<j\le3\}$ is induced. Thus $|\Omega(3)|=2$. Ties are limits of the two strict orders, and positive semidefiniteness is closed. $\square$

\refstepcounter{lemma}\label{lem:2}\textbf{Lemma \thelemma{} (exact PSD test).} A real symmetric three-by-three matrix is PSD exactly when $e_1,e_2,e_3\ge0$, where $e_r$ is the sum of its principal minors of order $r$.

\textbf{Proof.} Necessity follows from the eigenvalues. Conversely its characteristic polynomial is $t^3-e_1t^2+e_2t-e_3$. If $t<0$ and the three invariants are nonnegative, this expression is strictly negative, so a negative real eigenvalue is impossible. All eigenvalues are real by symmetry. The argument includes singular matrices. $\square$

\refstepcounter{lemma}\label{lem:3}\textbf{Lemma \thelemma{} (rank-deficient two-qutrit spectra).} The only rank-deficient APPT spectrum for $d=9$ is $(1^{8},0)/8$.

\textbf{Proof.} If $\lambda_9=0$, positivity of $L_1$ forces its first row and column to vanish: a zero diagonal entry in a PSD matrix forces each adjacent entry to be zero by its two-by-two principal minors. Thus $\lambda_8=\lambda_1$. Ordering gives $\lambda_1=\cdots=\lambda_8=1/8$. Conversely direct substitution gives $L_1=\operatorname{diag}(0,1/4,1/4)$ and $L_2=\operatorname{diag}(0,1/4,1/4)$. $\square$

\textbf{Theorem $1'$ (single-matrix formulation).} Define
\[
\Lambda_1(d)=\{\lambda_1\ge\cdots\ge\lambda_d\ge0:\ \sum_i\lambda_i=1,\ L_1(\lambda)\succeq0\}.
\]
For every integer $n\ge3$, the maximum of $P$ over $\Lambda_1(3n)$ is $M(n)$, with unique maximizing spectrum $\lambda^*(n)$. The upper bound and equality exclusion use only $L_1$, as is also implicit in Tran's purity proof \citep{tranqutrit2026}. The second calibration row in Appendix~\ref{app:B} witnesses strict containment of APPT spectra in $\Lambda_1(9)$.

\section{A fixed-dimensional framework for spectral optimization}\label{sec:proof}
The same nine-variable reduction gives the known purity benchmark and the three higher-moment thresholds. We first pass from the ordered spectrum to a cone, then optimize over its generating rays.

\subsection{Five necessary cuts and a fixed cone}\label{sec:4}
Use the functionals $h_v$ and ordered vector list $\mathcal V$ from Section~\ref{sec:7}; $K_q(d)$ imposes the first $q$ inequalities $h_v\ge0$.
Table~\ref{tab:cuts} reconstructs the five directions. The directions $(1,1,0)$ and $(1,1,1)$ span the respective kernels of $L_1$ at the two candidate maximizing spectra: the matrices are $b\left(\begin{smallmatrix}2&-2&0\\-2&2&0\\0&0&2\end{smallmatrix}\right)$ and $b(3I_3-\mathbf1\mathbf1^T)$. The other three directions remove spurious optima of successive outer relaxations, as the exact examples below show.

\begin{table*}[t]\centering\small
\caption{\label{tab:cuts}Reconstruction of the cut directions. A negative value in the last column excludes the displayed maximizer of the preceding relaxation.}
\begin{tabular}{c c l c c}\toprule
Cuts already used & $n$ & Spurious maximizing spectrum & Added $v$ & $h_v$\\\midrule
1 & 3 & $(3,3,1^7)/13$ & $(1,1,1)$ & $-1/13$\\
2 & 3 & $(1^7,0,0)/7$ & $(2,1,0)$ & $-1/7$\\
3 & 4 & $(3,2,1^{10})/15$ & $(2,2,1)$ & $-1/15$\\
4 & 8 & $(6,3,2^{22})/53$ & $(3,3,1)$ & $-1/53$\\\bottomrule
\end{tabular}\end{table*}

Every APPT spectrum lies in each of these outer polytopes. The extra constraints matter for higher powers even when purity gives no warning. At $n=14$, $\lambda=(3,2,1^{40})/45$ has first four cut values $(0,0,1,-1)/45$. Its purity $53/2025$ is below $3/112$, but its third moment $1/1215$ exceeds $7/8748$. Thus even the first three cuts here would give a loose third-moment bound.

Put $\delta_i=\lambda_i-\lambda_{i+1}$ with $\lambda_{d+1}=0$. Then $\delta_i\ge0$, $\lambda_j=\sum_{i\ge j}\delta_i$, and $\sum_{i=1}^{d} i\,\delta_i=1$. A cut becomes $\sum_i H_{v,i}\delta_i\ge0$, where $H_{v,i}$ is the prefix sum of the coefficients of $h_v$. For every one of the five cuts, all columns with $3\le i\le d-6$ are identical. The distinct positions are

\[
\begin{gathered}
I(d,k)=(1,2,k,d-5,d-4,d-3,d-2,d-1,d),\\
3\le k\le d-6.
\end{gathered}
\]
Their common coefficient matrix is independent of $d$:

\[
H=\begin{pmatrix}-1&-1&-1&-1&-1&-1&0&1&2\\-1&-2&-3&-2&-1&0&1&2&3\\-2&-2&-2&-2&-2&-2&-1&1&5\\-4&-6&-8&-7&-5&-3&1&5&9\\-9&-12&-15&-14&-11&-8&1&10&19\end{pmatrix}.
\]
Let $C_q=\{z\in\mathbb R^9:z\ge0,\ H_{1:q}z\ge0\}$.

\refstepcounter{lemma}\label{lem:4}\textbf{Lemma \thelemma{} (dimension reduction).} Every extreme ray of the full gap cone for $K_q(d)$ is obtained from an extreme ray $z$ of $C_q$ by placing its third coordinate at one position $k\in\{3,\ldots,d-6\}$ and the remaining coordinates at the other positions of $I(d,k)$. A ray with $z_3=0$ needs only one copy. After division by $T=\sum_r I_r(d,k)z_r$, these give exactly all vertices of $K_q(d)$.

\textbf{Proof.} Suppose the total middle mass is $s=\sum_{i=3}^{d-6}\delta_i>0$. For each positive middle coordinate form $\delta^{(i)}$ by concentrating all mass $s$ at $i$ while retaining every outer coordinate. Identical cut columns imply that each $\delta^{(i)}$ is feasible and $\delta=\sum_i(\delta_i/s)\delta^{(i)}$. If at least two middle coordinates are positive, these vectors are nonproportional, so the original ray is not extreme. With a single middle position, compression is a linear isomorphism between the corresponding coordinate faces of the full cone and $C_q$. Nonnegativity forces every conic decomposition to stay on this face; hence extremality is preserved in both directions. The zero-middle case is the same face argument. Finally the trace functional is strictly positive on every nonzero nonnegative gap vector. Slicing a pointed cone by a strictly positive functional bijects its extreme rays with the vertices of the slice. $\square$

\refstepcounter{lemma}\label{lem:5}\textbf{Lemma \thelemma{} (exhaustive active-set enumeration).} For a polytope in $\mathbb R^9$ defined by one trace equality and finitely many linear inequalities, a feasible point is a vertex if and only if the trace row together with eight linearly independent active inequality rows determines it uniquely.

\textbf{Proof.} At a vertex, if the trace row and all active rows have rank below nine, there is a nonzero direction annihilated by them. Both sufficiently small signed displacements remain feasible, because the other finitely many inequalities have positive slack. This contradicts extremality. Therefore eight active rows can complete the trace row to a basis. Conversely a feasible unique solution of such a system cannot be a nontrivial convex combination of feasible points: each active inequality must vanish at both points, and uniqueness makes them identical. $\square$

Apply Lemma~\ref{lem:5} to $C_q\cap\{\sum z_i=1\}$. Exact enumeration of $\binom{13}{8}=1287$ bases for $q=4$ gives $495$ singular, $720$ infeasible and $72$ feasible bases, representing $56$ distinct rays. For $q=5$, $\binom{14}{8}=3003=1208+1702+93$ bases give $85$ rays. There are respectively $16$ and $27$ rays with nonzero middle coordinate; therefore $K_4(d)$ and $K_5(d)$ have $16d-88$ and $27d-158$ vertices. The machine-readable certificates retain every feasible basis and primitive integer ray. A separate Gauss--Jordan enumeration reproduces both complete sets using cut rows reconstructed from the spectral ordering definition. The rejected-basis taxonomy depends on implementation; the exact sets of rays, rather than that taxonomy, are compared across algorithms.

\subsection{A certificate valid for every large dimension}\label{sec:5}
For a primitive ray $z$ write

\[
\begin{aligned}
T&=\sum_r I_rz_r=Ad+Bk+C,\\
N&=\sum_r I_r\left(z_r^2+2z_r\sum_{s>r}z_s\right)=ad+bk+c.
\end{aligned}
\]
The normalized spectrum has purity $N/T^2$, since $\sum_j\lambda_j^2=\sum_{r,s}\min(I_r,I_s)\delta_{I_r}\delta_{I_s}$. Both triples $(A,B,C)$ and $(a,b,c)$ are computed once from $z$.

\refstepcounter{lemma}\label{lem:6}\textbf{Lemma \thelemma{} (uniform quadratic bound).} For each of the 56 rays of $C_4$ and all real $d\ge27$, $3\le k\le d-6$,

\[
Q_z(d,k):=9(Ad+Bk+C)^2-8d(ad+bk+c)\ge0.
\]
Equality occurs only for $z=(0,0,1,0,0,0,0,0,1)$ with $k=d/3$, or $z=(0,3,0,0,0,0,0,0,2)$ with $d=27$.

\textbf{Proof and certificate.} Only $I_3z_3=kz_3$ contributes a $k$ term to $T$, so $B=z_3\ge0$ because $z\in C_q\subseteq\mathbb R^9_{\ge0}$. Thus $B<0$ is impossible. If $B=0$, then $b=0$ and $Q_z$ is a quadratic in $d$ alone. If $B>0$, the coefficient of $k^2$ is $9B^2>0$, and its unconstrained minimizer is

\[
k_0(d)=\frac{8b-18AB}{18B^2}d-\frac CB.
\]
Write $k_0(d)=sd+t$. For every stationary row of Supplement S2,
\begin{equation}\label{eq:interval-stationary}
0\le s\le1,\qquad 3\le27s+t\le21.
\end{equation}
Then $k_0(d)-3=s(d-27)+(27s+t-3)\ge0$ and $d-6-k_0(d)=(1-s)(d-27)+(21-27s-t)\ge0$ for all $d\ge27$. Every left-endpoint row satisfies
\begin{equation}\label{eq:interval-left}
s\le0,\qquad27s+t\le3,
\end{equation}
so $3-k_0(d)=(-s)(d-27)+(3-27s-t)\ge0$ throughout the same half-line. The remaining rows have $B=b=0$. Equations~\eqref{eq:interval-stationary} and~\eqref{eq:interval-left} thus cover each row on one interval.

Substituting the clipped minimizer into $Q_z$ gives a polynomial $p(d)$. Supplement S2 lists the three nonnegative coefficients of $p(27+t)$ for each row. Only two rows have zero constant term. On ray 22, $Q_z=(d-3k)^2$, with equality exactly at $k=d/3$. On ray 36 it equals $4(d-27)(d-3)$, with equality only at $d=27$ in the domain. Every other row has strictly positive constant term and hence a strictly positive minimum. $\square$

By Lemmas~\ref{lem:4} and~\ref{lem:6}, every vertex of $K_4(d)$ has purity at most $9/(8d)$ when $d\ge27$. A strictly convex function on a compact polytope attains its maximum only at vertices: any nontrivial convex combination has strictly smaller value than the corresponding average. Hence the same bound holds on the entire polytope. The first equality ray gives $n$ entries $1/(2n)$ and $2n$ entries $1/(4n)$ when $d=3n$.

For $d=27$ the other equality ray gives $(1/12,1/12,(1/30)^{25})$. It is not APPT, since

\[
L_1=\frac1{60}\begin{pmatrix}4&-3&-3\\-3&4&0\\-3&0&4\end{pmatrix},\qquad \det L_1=-1/27000.
\]
Thus exactly one maximizing spectrum of the relaxation is APPT, including $n=9$. We do not require uniqueness of the relaxation maximizer itself. Since $K_5(d)\subseteq K_4(d)$ and the APPT maximizer satisfies every cut, the five-cut relaxation is equally tight for all $n\ge9$.

\subsection{Small dimensions, attainment and the two-qutrit certificate}\label{sec:6}
For $3\le n\le8$, the 85 fixed rays of $C_5$ and all allowed integer middle positions give the exhaustive certificate in Table~\ref{tab:small}. In every row there is a single maximizing vertex, namely $(3,1^{3n-1})/(3n+2)$.

\begingroup\footnotesize\setlength{\tabcolsep}{3pt}\renewcommand{\arraystretch}{1.22}
\begin{table*}[t]
\centering
\caption{\label{tab:small}Finite purity check for $K_5(3n)$ in the first regime.}
\begin{tabular}{c c c c c}
\toprule
\textbf{n} & \textbf{d} & \textbf{Vertices of K5} & \textbf{Maximum purity} & \textbf{Maximizing vertices}\\\midrule

3 & 9 & 85 & 17/121 & 1\\
4 & 12 & 166 & 5/49 & 1\\
5 & 15 & 247 & 23/289 & 1\\
6 & 18 & 328 & 13/200 & 1\\
7 & 21 & 409 & 29/529 & 1\\
8 & 24 & 490 & 8/169 & 1\\
\bottomrule\end{tabular}
\end{table*}
\endgroup
The fifth cut is useful at $n=8$. With four cuts, the unique maximizing spectrum is $(6,3,2^{22})/53$ with purity $133/2809>8/169$. Its first matrix is $L_1=\frac1{53}\begin{pmatrix}4&-4&-1\\-4&4&0\\-1&0&4\end{pmatrix}$. Here $h_{(1,1,0)}=0$, whereas $h_{(3,3,1)}=-1/53$ (the unhalved quadratic form is $-2/53$). This is a counterexample to the four-cut relaxation at this dimension, not a counterexample to the APPT purity bound.

The same argument proves Theorem $1'$ before using APPT sufficiency. Every spectrum in $\Lambda_1(d)$ lies in $K_5(d)$. For $3\le n\le8$ the latter has a unique maximizing vertex; strict convexity excludes equality at any nonvertex. For $n\ge9$, Lemma~\ref{lem:6} leaves only the balanced family and the extra $d=27$ spectrum $(1/12,1/12,(1/30)^{25})$. Its determinant $\det L_1=-1/27000$ excludes it already from $\Lambda_1(27)$. Thus only $\lambda^*(n)$ remains. The following direct substitutions establish its feasibility and also give APPT attainment, making Theorem~\ref{thm:1} a corollary of Theorem $1'$ and Hildebrand's necessity.

For the first-branch maximizing spectrum, setting $b=1/(d+2)$ gives

\[
L_1=b\begin{pmatrix}2&-2&0\\-2&2&0\\0&0&2\end{pmatrix},\qquad
L_2=b\begin{pmatrix}2&-2&0\\-2&2&0\\0&0&2\end{pmatrix}.
\]
Both matrices have eigenvalues $0,2b,4b$. For the second-branch spectrum set $b=1/(4n)$. Then $L_1=b(3I_3-\mathbf1\mathbf1^T)$ and $L_2=b(3I_3-\mathbf1\mathbf1^T)$, both with eigenvalues $0,3b,3b$. Hildebrand's sufficient direction gives APPT attainment. They also satisfy the sufficient condition of Jivulescu et al. \citep[Theorem 7.2]{jivulescu2015} and AKW \citep[Theorem 6.2]{akw2026}, namely $\lambda_1+\lambda_2\le 2\lambda_d+\lambda_{d-1}+\lambda_{d-2}$. The Lean development proves attainment directly using a pure-state perturbation and a positive contraction, without invoking the sufficient direction of Hildebrand's criterion. Unitary invariance and the spectral theorem yield the orbit in Theorem~\ref{thm:1}.

\refstepcounter{corollary}\label{cor:1}\textbf{Corollary \thecorollary{} (two qutrits, cf.\ Chen and Klco \citep[Theorem II.6]{chenklco2026}).} The maximum purity is $17/121$, and equality holds exactly on the $U(9)$ orbit of $\operatorname{diag}(3,1^8)/11$.

A smaller certificate proves this case directly. The first three cuts are

\[
\begin{gathered}
\lambda_1\le\lambda_7+\lambda_8+\lambda_9,\\
\lambda_1+\lambda_2+\lambda_3\le1/2,\\
2\lambda_1\le4\lambda_9+2\lambda_8+\lambda_7.
\end{gathered}
\]
Together with eight ordering inequalities and $\lambda_9\ge0$, these define a compact outer polytope $K_3(9)$ with twelve inequalities in the eight-dimensional trace slice. Lemma~\ref{lem:5} gives the exhaustive enumeration $\binom{12}{8}=495=72+360+63$: singular systems, infeasible unique solutions and feasible bases, respectively. After merging duplicates there are $49$ vertices. Their top three distinct purity values are $17/121$, $5/36$ and $3/22$. The largest occurs at the unique vertex $(3,1^8)/11$; exactly five of the 49 vertices satisfy both APPT matrices. Supplement, Section S1 gives all 49 spectra, purities, gaps and active faces. Strict convexity, followed by the explicit attainment check above, proves the corollary. The gap to the next vertex is $7/4356$.

\section{Proof of the higher-moment theorem}\label{sec:moments-proof}
\textbf{Proof.} Strict convexity reduces the problem to vertices. Lemma~\ref{lem:4} and the 56 rays printed in Supplement S2 give all vertices of $K_4(d)$. No five-cut ray file is needed. For a ray $z$ put $s_j=\sum_{i=j}^9 z_i$. The lengths of its constant spectral blocks, before normalization, are
\[
1,\ 1,\ k-2,\ d-5-k,\ 1,\ 1,\ 1,\ 1,\ 1.
\]
For $p\in\{3,4,5\}$, summing each length times $s_j^p$ gives $N_p=a_p d+b_p k+c_p$. Thus $N_p$ and $T=Ad+Bk+C$ are affine in $(d,k)$, and the normalized moment is $N_p/T^p$. Both candidate spectra are APPT by the substitutions in Sections~\ref{sec:moments} and~\ref{sec:6}. We now compare every generator to those candidates.

\textbf{Below the transition.} For $p=3,4,5$, each $3\le n<n_p$ and each integer $3\le k\le d-6$, direct integer comparison gives
\[
 (d+3^p-1)T^p-(d+2)^p N_p\ge0.
\]
Equality holds only on row 45 of S2, independent of $k$. This is the first spectrum in Theorem~\ref{thm:moments}. Supplement S5 gives the exhaustive loop and its sizes.

\textbf{At and above the transition.} Put $D_p=3n_p$. For each order we separate row 22 from the other 55 rows by a constant $\gamma_p$ after scaling the moment by $d^{p-1}$. Use
\[
\begin{array}{c|ccc}
 p&D_p&\gamma_p&[l_p,u_p]\\\hline
 3&42&141/100&[27/100,3/10]\\
 4&69&97/50&[23/100,13/50]\\
 5&114&23/8&[1/5,2/9]
\end{array}
\]
For $d\ge D_p$, round $k_*(p)$ to a nearest integer $k$. The resulting $x=k/d$ differs from $k_*(p)/d$ by at most $1/(2D_p)$, so it lies in the displayed interval and $3\le k\le d-6$. The function
\[
 d^{p-1}F_p(k)=\frac{1+(2^p-1)x}{(1+x)^p}
\]
increases up to its continuous maximum and then decreases. Substitution at both endpoints gives values strictly above $\gamma_p$. Thus a feasible member of row 22 beats this threshold.

For each other row take the positive rational $L$ specified in S5. Convexity of $y^p$ at $y=L$ gives
\[
 \frac{T^p}{d^{p-1}}\ge L^{p-1}\big[pT-(p-1)Ld\big].
\]
The difference
\[
 R=\gamma_p L^{p-1}\big[pT-(p-1)Ld\big]-N_p
\]
is affine in $(d,k)$. Write $R=Xd+Yk+Z$. For all 55 rows at each order the four rational checks in S5 give
\[
 R(D_p,3),\ R(D_p,D_p-6)>0,\quad X,\ X+Y\ge0 .
\]
The endpoint values stay positive as $d$ grows, by the two slope checks. Interpolation covers every $3\le k\le d-6$. Therefore $d^{p-1}N_p/T^p<\gamma_p$ on every competing row. This proves the claimed change of family for all $n$.

It remains to rule out ties between different multiplicities on ray 22. Put $c=2^p-1$ and let $M$ be the maximum within this family. The function
\[
 g(x)=M(d+x)^p-d-cx
\]
is strictly convex on $[3,d-6]$ and nonnegative at all admissible integers. Two distinct integer zeros would have to be adjacent, since any intermediate integer would give $g<0$. Set $s=d+k$ and $t=d+ck$. Equality at $k$ and $k+1$ would require
\[
 t(s+1)^p=(t+c)s^p.
\]
Since $s$ and $s+1$ are coprime, $s^p$ divides $t$. This is impossible because $s\ge12$ and $0<t\le31s<s^p$. The exclusion of ties between families proved above now gives one maximizing spectrum at each order and hence a single unitary orbit. $\square$

These are sharp initial ranges, not computing cutoffs. At $n=14$, $d=42$, the spectrum
\[
\lambda=((1/27)^{12},(1/54)^{30})
\]
has $L_1=L_2=(3I_3-J_3)/54\succeq0$, with eigenvalues $0,3/54,3/54$, but
\[
\begin{gathered}
\sum_i\lambda_i^3=\frac7{8748}>\frac{17}{21296}=\frac{42+26}{44^3},\\
\frac7{8748}-\frac{17}{21296}=\frac{89}{46574352}.
\end{gathered}
\]
For the fourth moment the first failure is $n=23$: the ratio-two member with $d=69$, $k=17$ has moment $81/13675204>149/25411681$. For the fifth moment the first failure is $n=38$. At $d=114$ the optimizer has 24 entries $1/69$ and 90 entries $1/138$, giving
\[
 F_5(24)=\frac{143}{8341500528}>\frac{89}{5250854144}=A_5 .
\]

\section{Absolute separability and its conditional extension}\label{sec:as}
\refstepcounter{corollary}\label{cor:2}\textbf{Corollary \thecorollary{} (absolute separability; conditional attainment in the second branch).} We recover the AS purity value in Tran \citep[Theorem A]{tranqutrit2026}. Every AS state on $\mathbb C^3\otimes\mathbb C^n$ satisfies $P(\rho)\le M(n)$, unconditionally. For $3\le n\le8$,

\[
\max_{\rho\in\mathrm{AS}_{3,n}}P(\rho)=\frac{3n+8}{(3n+2)^2},
\]
and equality holds exactly on the first maximizing orbit of Theorem~\ref{thm:1}. Let $r$ be the smaller local dimension and $R=\lambda_{\max}/\lambda_{\min}$ for a full-rank state. Kondra et al. \citep[Theorem 1, Eq.~(7)]{kondra2026} state that complete absolute separability is equivalent to $R\le(r+1)/(r-1)$. This includes $R=2$ when $r=3$. For $n\ge9$, our proof assumes only the external sufficient implication for $R<2$ at $r=3$, which gives CAS and hence AS. Under that assumption,

\[
\max_{\rho\in\mathrm{AS}_{3,n}}P(\rho)=\frac{3}{8n},
\]
with equality exactly on the second orbit of Theorem~\ref{thm:1}. The dependency here concerns AS attainment. The APPT optimization and the AS upper bound are unconditional.

\textbf{Proof.} The inclusion $\mathrm{AS}_{3,n}\subseteq\mathrm{APPT}_{3,n}$ proves the unconditional upper bound. For sharpness, we prove AS of the first maximizing orbit directly and of the second orbit under the stated external assumption. In the first branch every member has the form $(I_d+2|\psi\rangle\langle\psi|)/(d+2)$. Here is a direct separable decomposition, consistent with Vidal and Tarrach \citep{vidaltarrach1999}. In local Schmidt bases write $|\psi\rangle=\sum_{i=1}^3s_i|ii\rangle$, $s_i\ge0$, $\sum_i s_i^2=1$, allowing zeros. For $\theta_i\in\{0,2\pi/3,4\pi/3\}$ independently and uniformly, form the unnormalized product vector

\[
|p_\theta\rangle=\left(\sum_i\sqrt{s_i}e^{\mathrm i\theta_i}|i\rangle\right)\otimes\left(\sum_j\sqrt{s_j}e^{-\mathrm i\theta_j}|j\rangle\right).
\]
The finite average over the 27 choices is

\[
G:=\mathbb E_\theta|p_\theta\rangle\langle p_\theta|=|\psi\rangle\langle\psi|+\sum_{i\ne j}s_i s_j|ij\rangle\langle ij|.
\]
Indeed the phase average vanishes unless the positive and negative phase indices pair; the diagonal terms occur only once. Therefore

\[
I_d+2|\psi\rangle\langle\psi|=2G+\left(I_d-2\sum_{i\ne j}s_i s_j|ij\rangle\langle ij|\right).
\]
The second summand is diagonal in a product basis with nonnegative coefficients, because $2s_i s_j\le s_i^2+s_j^2\le1$. Both summands are separable positive operators; after division by their total trace $d+2$ they give the claimed state. This applies to every $|\psi\rangle$, proving absolute separability of the whole first orbit without a numerical separability test.

For the conditional second branch it suffices to assume the strict interior of the cited condition. The separable density matrices form a compact set (the convex hull of the compact pure-product set in finite dimension). Therefore AS, the intersection of its inverse images under all unitary conjugations, is closed. For $0<\epsilon<1/(6n)$ set
\[
a_\epsilon=\frac1{2n}-\epsilon,\qquad b_\epsilon=\frac1{4n}+\frac\epsilon2,\qquad
\lambda_\epsilon=(a_\epsilon^n,b_\epsilon^{2n}).
\]
Then $a_\epsilon>b_\epsilon>0$, $na_\epsilon+2nb_\epsilon=1$, and $2b_\epsilon-a_\epsilon=2\epsilon>0$, so the largest-to-smallest ratio is strictly less than two. For each fixed $V\in U(3n)$ the cited implication for ratios below two gives $V\operatorname{diag}(\lambda_\epsilon)V^*\in\mathrm{AS}$. Taking $\epsilon\downarrow0$ and using closedness proves the whole limiting orbit AS. Finally any AS maximizer is an APPT maximizer, giving the equality classification. $\square$

\textbf{Consequence of Tran's inner-polytope theorem.} For $m=3$, Tran \citep[Theorem~C]{trangeneral2026} gives the sufficient AS condition
\[
  \lambda_1+\lambda_2\le 2\lambda_d+\lambda_{d-1}+\lambda_{d-2}.
\]
Both maximizing families saturate it. If $b$ is the least eigenvalue, the first two entries sum to $3b+b$ or $2b+2b$, and the last three are $b$. Thus, invoking this external theorem, every maximizing orbit in Theorems~\ref{thm:1} and~\ref{thm:moments} is AS. The inclusion of AS in APPT transfers the four maxima and their unique spectra to AS. This route uses the cited separability result, whose proof in Sec.~6.1 of that work also uses a spectral ratio criterion. It supplies no independent verification of that criterion.

\section{Computational methods}\label{sec:8}
All mathematical comparisons use exact integers and rationals. We checked both generator lists by active-set enumeration and with lrsgmp. The ancillary files in the arXiv source include the code and recorded outputs. Lean~4 derives the necessary matrix inequalities from the all-unitary APPT definition, proves cone generation and verifies the maxima and unique orbits for orders two through five. At $n=14,23$ the formal statements establish existence of activatable states with the specified moment signs. Separability of the displayed inputs follows on paper from diagonality in a product basis. Additional formal checks cover the first dimension where only the fifth test certifies NPT generation and the constrained maximum in Supplement S6.4. The all-$n$ continuity argument, fixed witnesses, negativity estimates and AS arguments have paper proofs. Four quantum modules adapt trureturing \citep{trureturing2026}. Its all-$n$ purity theorem is not imported. Supplement S3 explains how to obtain and run the package.

\section{Discussion}\label{sec:9}
The questions of whether NPT generation is possible and which operation realizes it require different information. A single measured moment above its cutoff settles existence. The four inputs in Table~\ref{tab:selective} show that choosing the moment can change the answer supplied by a threshold test. For the explicit construction, the target basis is fixed but the global unitary depends on the input eigenbasis. In an experiment a lower confidence bound on the moment would have to exceed its cutoff before drawing the corresponding conclusion.

The dimension reduction applies to all four orders. Its tightness depends on the objective. For purity at $n=8$ the first four cuts admit a spurious maximizer, whereas orders three through five need only those four cuts for all $n\ge3$. The von Neumann entropy on $K_3(9)$ has a non-APPT minimizer $(3^3,2^5,0)/19$. Extending the method to other orders or to entropy requires a separate optimality argument.

Coincidence of these moment extrema for AS and APPT does not establish equality of the two sets. Our results concern NPT generation under unrestricted global control.

\section*{AI use disclosure}
The author used OpenAI Codex and Anthropic Claude tools, including Claude Code, for mathematical exploration, implementation, pre-review, literature searches, drafting, and plotting. The author specified the questions, imposed exact arithmetic and requested separate checks of the proofs and code. Verification included rational recomputation, tests with damaged certificates, and Lean kernel checks of the stated formal results. The current revision used GPT-6 through Codex. Exact versions for some earlier sessions were unavailable. The author is responsible for the manuscript.

\begin{acknowledgments}
The author thanks Shuheng Liu (Atominstitut, TU Wien, Austria) for introducing him to the longstanding open problem that motivated this work and for carefully reading several drafts. His comments helped clarify what spectral moments alone can certify and what information and control are needed to implement the proposed operation.
\end{acknowledgments}

\appendix
\section{Calibration}\label{app:B}
Each PSD decision checks all three invariants. The first two spectra force different outcomes for the two matrices and detect a missing matrix or a sixth/seventh-index exchange. The singular tests also rule out a determinant-only PSD implementation.

\begingroup\footnotesize\setlength{\tabcolsep}{3pt}\renewcommand{\arraystretch}{1.22}
\begin{widetext}
\centering
\begin{tabular}{p{.23\linewidth}p{.235\linewidth}p{.235\linewidth}p{.07\linewidth}p{.105\linewidth}}
\toprule
\textbf{Input} & \textbf{L1: (e1,e2,e3)} & \textbf{L2: (e1,e2,e3)} & \textbf{APPT} & \textbf{Purity}\\\midrule

(7,6,6,6,6,6,2,2,2)/43 & (20/43,87/1849,-108/79507) & (28/43,199/1849,84/79507) & No & 241/1849\\
(6,6,4,4,4,4,3,3,1)/35 & (16/35,9/175,0) & (18/35,78/1225,-16/42875) & No & 31/245\\
(1,0,0,0,0,0,0,0,0) & (0,-1,0) & (0,-1,0) & No & 1\\
(3,1,1,1,1,1,1,1,1)/11 & (6/11,8/121,0) & (6/11,8/121,0) & Yes & 17/121\\
\bottomrule\end{tabular}
\end{widetext}
\endgroup
For the first input, L1 is indefinite and L2 is positive definite. For the second, L1 is PSD of rank two and L2 is indefinite. In the third, determinant zero coexists with negative second invariant. The fourth checks attainment on a singular boundary.

\section{Certificate structure}\label{app:outline}
Supplement S1 records the 49 two-qutrit vertices. S2 gives the 56 rays and purity polynomials. S5 supplies the higher-moment comparison rule. The code described in S3 includes both generator lists and checks all intervals and equality cases.

\bibliographystyle{apsrev4-2}
\bibliography{references}

\begin{thebibliography}{21}%
\makeatletter
\providecommand \@ifxundefined [1]{%
 \@ifx{#1\undefined}
}%
\providecommand \@ifnum [1]{%
 \ifnum #1\expandafter \@firstoftwo
 \else \expandafter \@secondoftwo
 \fi
}%
\providecommand \@ifx [1]{%
 \ifx #1\expandafter \@firstoftwo
 \else \expandafter \@secondoftwo
 \fi
}%
\providecommand \natexlab [1]{#1}%
\providecommand \enquote  [1]{``#1''}%
\providecommand \bibnamefont  [1]{#1}%
\providecommand \bibfnamefont [1]{#1}%
\providecommand \citenamefont [1]{#1}%
\providecommand \href@noop [0]{\@secondoftwo}%
\providecommand \href [0]{\begingroup \@sanitize@url \@href}%
\providecommand \@href[1]{\@@startlink{#1}\@@href}%
\providecommand \@@href[1]{\endgroup#1\@@endlink}%
\providecommand \@sanitize@url [0]{\catcode `\\12\catcode `\$12\catcode
  `\&12\catcode `\#12\catcode `\^12\catcode `\_12\catcode `\%12\relax}%
\providecommand \@@startlink[1]{}%
\providecommand \@@endlink[0]{}%
\providecommand \url  [0]{\begingroup\@sanitize@url \@url }%
\providecommand \@url [1]{\endgroup\@href {#1}{\urlprefix }}%
\providecommand \urlprefix  [0]{URL }%
\providecommand \Eprint [0]{\href }%
\providecommand \doibase [0]{https://doi.org/}%
\providecommand \selectlanguage [0]{\@gobble}%
\providecommand \bibinfo  [0]{\@secondoftwo}%
\providecommand \bibfield  [0]{\@secondoftwo}%
\providecommand \translation [1]{[#1]}%
\providecommand \BibitemOpen [0]{}%
\providecommand \bibitemStop [0]{}%
\providecommand \bibitemNoStop [0]{.\EOS\space}%
\providecommand \EOS [0]{\spacefactor3000\relax}%
\providecommand \BibitemShut  [1]{\csname bibitem#1\endcsname}%
\let\auto@bib@innerbib\@empty
\bibitem [{\citenamefont {Tran}(2026{\natexlab{a}})}]{tranqutrit2026}%
  \BibitemOpen
  \bibfield  {author} {\bibinfo {author} {\bibfnamefont {A.~T.}\ \bibnamefont
  {Tran}},\ }\href {https://arxiv.org/abs/2611.01306v1} {\bibinfo {title}
  {Maximum purity of absolutely separable and absolutely {PPT} states in
  qutrit--qudit systems}} (\bibinfo {year} {2026}{\natexlab{a}}),\ \Eprint
  {https://arxiv.org/abs/2611.01306} {arXiv:2611.01306 [quant-ph]} \BibitemShut
  {NoStop}%
\bibitem [{\citenamefont {Ekert}\ \emph {et~al.}(2002)\citenamefont {Ekert},
  \citenamefont {Alves}, \citenamefont {Oi}, \citenamefont {Horodecki},
  \citenamefont {Horodecki},\ and\ \citenamefont {Kwek}}]{ekert2002}%
  \BibitemOpen
  \bibfield  {author} {\bibinfo {author} {\bibfnamefont {A.~K.}\ \bibnamefont
  {Ekert}}, \bibinfo {author} {\bibfnamefont {C.~M.}\ \bibnamefont {Alves}},
  \bibinfo {author} {\bibfnamefont {D.~K.~L.}\ \bibnamefont {Oi}}, \bibinfo
  {author} {\bibfnamefont {M.}~\bibnamefont {Horodecki}}, \bibinfo {author}
  {\bibfnamefont {P.}~\bibnamefont {Horodecki}},\ and\ \bibinfo {author}
  {\bibfnamefont {L.~C.}\ \bibnamefont {Kwek}},\ }\href
  {https://doi.org/10.1103/PhysRevLett.88.217901} {\bibfield  {journal}
  {\bibinfo  {journal} {Physical Review Letters}\ }\textbf {\bibinfo {volume}
  {88}},\ \bibinfo {pages} {217901} (\bibinfo {year} {2002})}\BibitemShut
  {NoStop}%
\bibitem [{\citenamefont {Mallick}\ \emph {et~al.}(2026)\citenamefont
  {Mallick}, \citenamefont {Mukherjee}, \citenamefont {Ganguly},\ and\
  \citenamefont {Majumdar}}]{mallick2026}%
  \BibitemOpen
  \bibfield  {author} {\bibinfo {author} {\bibfnamefont {B.}~\bibnamefont
  {Mallick}}, \bibinfo {author} {\bibfnamefont {S.}~\bibnamefont {Mukherjee}},
  \bibinfo {author} {\bibfnamefont {N.}~\bibnamefont {Ganguly}},\ and\ \bibinfo
  {author} {\bibfnamefont {A.~S.}\ \bibnamefont {Majumdar}},\ }\href
  {https://doi.org/10.1103/x56c-2yp1} {\bibfield  {journal} {\bibinfo
  {journal} {Physical Review A}\ }\textbf {\bibinfo {volume} {113}},\ \bibinfo
  {pages} {012433} (\bibinfo {year} {2026})}\BibitemShut {NoStop}%
\bibitem [{\citenamefont {Hildebrand}(2007)}]{hildebrand2007}%
  \BibitemOpen
  \bibfield  {author} {\bibinfo {author} {\bibfnamefont {R.}~\bibnamefont
  {Hildebrand}},\ }\href {https://doi.org/10.1103/PhysRevA.76.052325}
  {\bibfield  {journal} {\bibinfo  {journal} {Physical Review A}\ }\textbf
  {\bibinfo {volume} {76}},\ \bibinfo {pages} {052325} (\bibinfo {year}
  {2007})},\ \bibinfo {note}
  {\href{https://arxiv.org/abs/quant-ph/0502170v1}{arXiv:quant-ph/0502170v1},
  Corollary 4 and Eq. (5)}\BibitemShut {NoStop}%
\bibitem [{\citenamefont {Ahiable}\ \emph {et~al.}(2026)\citenamefont
  {Ahiable}, \citenamefont {Kothakonda},\ and\ \citenamefont
  {Winter}}]{akw2026}%
  \BibitemOpen
  \bibfield  {author} {\bibinfo {author} {\bibfnamefont {J.}~\bibnamefont
  {Ahiable}}, \bibinfo {author} {\bibfnamefont {N.~B.~T.}\ \bibnamefont
  {Kothakonda}},\ and\ \bibinfo {author} {\bibfnamefont {A.}~\bibnamefont
  {Winter}},\ }\href@noop {} {\bibinfo {title} {The geometry of absolute
  separability and other convex matrix properties from spectrum}},\ \bibinfo
  {howpublished}
  {\href{https://arxiv.org/abs/2608.03390v2}{arXiv:2608.03390v2}} (\bibinfo
  {year} {2026})\BibitemShut {NoStop}%
\bibitem [{\citenamefont {Johnston}(2013)}]{johnston2013}%
  \BibitemOpen
  \bibfield  {author} {\bibinfo {author} {\bibfnamefont {N.}~\bibnamefont
  {Johnston}},\ }\href {https://doi.org/10.1103/PhysRevA.88.062330} {\bibfield
  {journal} {\bibinfo  {journal} {Phys. Rev. A}\ }\textbf {\bibinfo {volume}
  {88}},\ \bibinfo {pages} {062330} (\bibinfo {year} {2013})}\BibitemShut
  {NoStop}%
\bibitem [{\citenamefont {Song}\ and\ \citenamefont
  {Chen}(2025)}]{songchen2025}%
  \BibitemOpen
  \bibfield  {author} {\bibinfo {author} {\bibfnamefont {Z.}~\bibnamefont
  {Song}}\ and\ \bibinfo {author} {\bibfnamefont {L.}~\bibnamefont {Chen}},\
  }\href {https://doi.org/10.1103/7pnp-qgrq} {\bibfield  {journal} {\bibinfo
  {journal} {Physical Review A}\ }\textbf {\bibinfo {volume} {112}},\ \bibinfo
  {pages} {022409} (\bibinfo {year} {2025})}\BibitemShut {NoStop}%
\bibitem [{\citenamefont {Dung}\ and\ \citenamefont {Khoi}(2025)}]{dung2025}%
  \BibitemOpen
  \bibfield  {author} {\bibinfo {author} {\bibfnamefont {H.~P.}\ \bibnamefont
  {Dung}}\ and\ \bibinfo {author} {\bibfnamefont {V.~T.}\ \bibnamefont
  {Khoi}},\ }\href@noop {} {\bibinfo {title} {On the maximum purity of
  absolutely separable bipartite states}},\ \bibinfo {howpublished}
  {\href{https://arxiv.org/abs/2510.19508v1}{arXiv:2510.19508v1}} (\bibinfo
  {year} {2025})\BibitemShut {NoStop}%
\bibitem [{\citenamefont {Chen}\ and\ \citenamefont
  {Klco}(2026)}]{chenklco2026}%
  \BibitemOpen
  \bibfield  {author} {\bibinfo {author} {\bibfnamefont {M.}~\bibnamefont
  {Chen}}\ and\ \bibinfo {author} {\bibfnamefont {N.}~\bibnamefont {Klco}},\
  }\href@noop {} {\bibinfo {title} {Susceptibility of qudit-qudit entanglement
  to quantum noise: insights from the negativity rank}},\ \bibinfo
  {howpublished}
  {\href{https://arxiv.org/abs/2610.10820v1}{arXiv:2610.10820v1}} (\bibinfo
  {year} {2026})\BibitemShut {NoStop}%
\bibitem [{\citenamefont {Tran}(2026{\natexlab{b}})}]{tranearly2026}%
  \BibitemOpen
  \bibfield  {author} {\bibinfo {author} {\bibfnamefont {A.~T.}\ \bibnamefont
  {Tran}},\ }\href@noop {} {\bibinfo {title} {An upper bound for the purity of
  absolutely positive partial transpose states}},\ \bibinfo {howpublished}
  {\href{https://arxiv.org/abs/2608.09832v1}{arXiv:2608.09832v1}} (\bibinfo
  {year} {2026}{\natexlab{b}})\BibitemShut {NoStop}%
\bibitem [{\citenamefont {Tran}(2026{\natexlab{c}})}]{tran2026}%
  \BibitemOpen
  \bibfield  {author} {\bibinfo {author} {\bibfnamefont {A.~T.}\ \bibnamefont
  {Tran}},\ }\href@noop {} {\bibinfo {title} {Spectral optimization for
  absolutely {PPT} states: Purity, entropy, and volume decay}},\ \bibinfo
  {howpublished}
  {\href{https://arxiv.org/abs/2609.18568v1}{arXiv:2609.18568v1}} (\bibinfo
  {year} {2026}{\natexlab{c}})\BibitemShut {NoStop}%
\bibitem [{\citenamefont {{trureturing contributors}}(2026)}]{trureturing2026}%
  \BibitemOpen
  \bibfield  {author} {\bibinfo {author} {\bibnamefont {{trureturing
  contributors}}},\ }\href@noop {} {\bibinfo {title} {trureturing: quantum
  {APPT} formalization modules}},\ \bibinfo {howpublished}
  {\href{https://github.com/the-omega-institute/trureturing/tree/ab1259cb2539c9c72e2e27f329d1f421acc4a682}{commit
  ab1259cb} and
  \href{https://github.com/the-omega-institute/trureturing/pull/13834}{PR
  13834}} (\bibinfo {year} {2026})\BibitemShut {NoStop}%
\bibitem [{\citenamefont {Tran}(2026{\natexlab{d}})}]{trangeneral2026}%
  \BibitemOpen
  \bibfield  {author} {\bibinfo {author} {\bibfnamefont {A.~T.}\ \bibnamefont
  {Tran}},\ }\href {https://arxiv.org/abs/2611.01492v1} {\bibinfo {title}
  {Purity maxima, absolute separability, and spectral volumes of absolutely
  {PPT} states}} (\bibinfo {year} {2026}{\natexlab{d}}),\ \Eprint
  {https://arxiv.org/abs/2611.01492} {arXiv:2611.01492 [quant-ph]} \BibitemShut
  {NoStop}%
\bibitem [{\citenamefont {Wang}\ \emph {et~al.}(2026)\citenamefont {Wang},
  \citenamefont {Chen},\ and\ \citenamefont {Song}}]{wang2026}%
  \BibitemOpen
  \bibfield  {author} {\bibinfo {author} {\bibfnamefont {N.}~\bibnamefont
  {Wang}}, \bibinfo {author} {\bibfnamefont {L.}~\bibnamefont {Chen}},\ and\
  \bibinfo {author} {\bibfnamefont {Z.}~\bibnamefont {Song}},\ }\href
  {https://doi.org/10.1088/1402-4896/ae9148} {\bibfield  {journal} {\bibinfo
  {journal} {Physica Scripta}\ }\textbf {\bibinfo {volume} {101}},\ \bibinfo
  {pages} {315210} (\bibinfo {year} {2026})}\BibitemShut {NoStop}%
\bibitem [{\citenamefont {Xiong}\ and\ \citenamefont
  {Sze}(2026)}]{xiongsze2026}%
  \BibitemOpen
  \bibfield  {author} {\bibinfo {author} {\bibfnamefont {L.}~\bibnamefont
  {Xiong}}\ and\ \bibinfo {author} {\bibfnamefont {N.-S.}\ \bibnamefont
  {Sze}},\ }\href {https://doi.org/10.1063/5.0273779} {\bibfield  {journal}
  {\bibinfo  {journal} {Journal of Mathematical Physics}\ }\textbf {\bibinfo
  {volume} {67}},\ \bibinfo {pages} {012201} (\bibinfo {year}
  {2026})}\BibitemShut {NoStop}%
\bibitem [{\citenamefont {Rico}\ \emph {et~al.}(2026)\citenamefont {Rico},
  \citenamefont {Abellanet-Vidal}, \citenamefont {Kothakonda}, \citenamefont
  {Sanpera},\ and\ \citenamefont {Angl{\`e}s~Munn{\'e}}}]{rico2026}%
  \BibitemOpen
  \bibfield  {author} {\bibinfo {author} {\bibfnamefont {A.}~\bibnamefont
  {Rico}}, \bibinfo {author} {\bibfnamefont {J.}~\bibnamefont
  {Abellanet-Vidal}}, \bibinfo {author} {\bibfnamefont {N.~B.~T.}\ \bibnamefont
  {Kothakonda}}, \bibinfo {author} {\bibfnamefont {A.}~\bibnamefont
  {Sanpera}},\ and\ \bibinfo {author} {\bibfnamefont {G.}~\bibnamefont
  {Angl{\`e}s~Munn{\'e}}},\ }\href@noop {} {\bibinfo {title} {Entangling a
  quantum system to disentangle its parts}},\ \bibinfo {howpublished}
  {\href{https://arxiv.org/abs/2604.13169v2}{arXiv:2604.13169v2}} (\bibinfo
  {year} {2026})\BibitemShut {NoStop}%
\bibitem [{\citenamefont {Abellanet-Vidal}\ \emph {et~al.}(2025)\citenamefont
  {Abellanet-Vidal}, \citenamefont {M{\"u}ller-Rigat}, \citenamefont
  {Rajchel-Mieldzio{\'c}},\ and\ \citenamefont {Sanpera}}]{abellanet2025}%
  \BibitemOpen
  \bibfield  {author} {\bibinfo {author} {\bibfnamefont {J.}~\bibnamefont
  {Abellanet-Vidal}}, \bibinfo {author} {\bibfnamefont {G.}~\bibnamefont
  {M{\"u}ller-Rigat}}, \bibinfo {author} {\bibfnamefont {G.}~\bibnamefont
  {Rajchel-Mieldzio{\'c}}},\ and\ \bibinfo {author} {\bibfnamefont
  {A.}~\bibnamefont {Sanpera}},\ }\href
  {https://doi.org/10.1088/1361-6633/ae0cfa} {\bibfield  {journal} {\bibinfo
  {journal} {Reports on Progress in Physics}\ }\textbf {\bibinfo {volume}
  {88}},\ \bibinfo {pages} {107601} (\bibinfo {year} {2025})}\BibitemShut
  {NoStop}%
\bibitem [{\citenamefont {Vidal}\ and\ \citenamefont
  {Tarrach}(1999)}]{vidaltarrach1999}%
  \BibitemOpen
  \bibfield  {author} {\bibinfo {author} {\bibfnamefont {G.}~\bibnamefont
  {Vidal}}\ and\ \bibinfo {author} {\bibfnamefont {R.}~\bibnamefont
  {Tarrach}},\ }\href {https://doi.org/10.1103/PhysRevA.59.141} {\bibfield
  {journal} {\bibinfo  {journal} {Physical Review A}\ }\textbf {\bibinfo
  {volume} {59}},\ \bibinfo {pages} {141} (\bibinfo {year} {1999})}\BibitemShut
  {NoStop}%
\bibitem [{\citenamefont {Kondra}\ \emph {et~al.}(2026)\citenamefont {Kondra},
  \citenamefont {Barrios~Hita}, \citenamefont {Neumann}, \citenamefont
  {Kampermann},\ and\ \citenamefont {Bru{\ss}}}]{kondra2026}%
  \BibitemOpen
  \bibfield  {author} {\bibinfo {author} {\bibfnamefont {T.~V.}\ \bibnamefont
  {Kondra}}, \bibinfo {author} {\bibfnamefont {P.}~\bibnamefont
  {Barrios~Hita}}, \bibinfo {author} {\bibfnamefont {J.}~\bibnamefont
  {Neumann}}, \bibinfo {author} {\bibfnamefont {H.}~\bibnamefont
  {Kampermann}},\ and\ \bibinfo {author} {\bibfnamefont {D.}~\bibnamefont
  {Bru{\ss}}},\ }\href@noop {} {\bibinfo {title} {Fundamental limitations on
  entanglement extraction from purity}},\ \bibinfo {howpublished}
  {\href{https://arxiv.org/abs/2605.29197v1}{arXiv:2605.29197v1}} (\bibinfo
  {year} {2026})\BibitemShut {NoStop}%
\bibitem [{\citenamefont {Sakai}\ and\ \citenamefont
  {Iwata}(2016)}]{sakai2016}%
  \BibitemOpen
  \bibfield  {author} {\bibinfo {author} {\bibfnamefont {Y.}~\bibnamefont
  {Sakai}}\ and\ \bibinfo {author} {\bibfnamefont {K.-i.}\ \bibnamefont
  {Iwata}},\ }\href@noop {} {\bibinfo {title} {Sharp bounds between two
  {R\'enyi} entropies of distinct positive orders}},\ \bibinfo {howpublished}
  {\href{https://arxiv.org/abs/1605.00019v2}{arXiv:1605.00019v2}} (\bibinfo
  {year} {2016})\BibitemShut {NoStop}%
\bibitem [{\citenamefont {Jivulescu}\ \emph {et~al.}(2015)\citenamefont
  {Jivulescu}, \citenamefont {Lupa}, \citenamefont {Nechita},\ and\
  \citenamefont {Reeb}}]{jivulescu2015}%
  \BibitemOpen
  \bibfield  {author} {\bibinfo {author} {\bibfnamefont {M.~A.}\ \bibnamefont
  {Jivulescu}}, \bibinfo {author} {\bibfnamefont {N.}~\bibnamefont {Lupa}},
  \bibinfo {author} {\bibfnamefont {I.}~\bibnamefont {Nechita}},\ and\ \bibinfo
  {author} {\bibfnamefont {D.}~\bibnamefont {Reeb}},\ }\href
  {https://doi.org/10.1016/j.laa.2014.11.031} {\bibfield  {journal} {\bibinfo
  {journal} {Linear Algebra and its Applications}\ }\textbf {\bibinfo {volume}
  {469}},\ \bibinfo {pages} {276} (\bibinfo {year} {2015})},\ \bibinfo {note}
  {\href{https://arxiv.org/abs/1406.1277}{arXiv:1406.1277}}\BibitemShut
  {NoStop}%
\end{thebibliography}%

\end{document}


\maketitle
\renewcommand{\thesection}{S\arabic{section}}
Unprefixed section numbers and theorem references refer to the main text. The tables use exact rational arithmetic.

\section{Complete two-qutrit vertex certificate}\label{app:A}
The table gives all vertices of the three-cut relaxation $K_3(9)$. To reproduce it, solve the trace equation together with each eight-element subset of the twelve face equations. Of the 495 systems, 72 are singular, 360 have infeasible solutions and 63 yield feasible bases. Removing duplicate vertices gives the 49 rows below.

The labels H1 through H8 correspond to $\lambda_i-\lambda_{i+1}\ge0$, H9 to $\lambda_9\ge0$ and H10 through H12 to the three cuts of Corollary~1 in order. A positive rescaling does not change activity. The gap is $17/121-P(\lambda)$.

\subsection*{Nonredundancy of the three two-qutrit cuts}
Every proper subset of the three two-qutrit cuts gives a strictly larger relaxed maximum. This establishes their nonredundancy for this certificate, without claiming minimality of all possible cut systems. Write A=(1,1,0), B=(1,1,1), C=(2,1,0).

\begingroup\footnotesize\setlength{\tabcolsep}{3pt}\renewcommand{\arraystretch}{1.22}
\begin{longtable}{p{0.3\linewidth}p{0.3\linewidth}p{0.3\linewidth}}
\toprule
\textbf{Retained cuts} & \textbf{Vertices} & \textbf{Maximum}\\\midrule
\endfirsthead
\textbf{Retained cuts} & \textbf{Vertices} & \textbf{Maximum}\\\midrule
\endhead
None & 9 & 1\\
A & 15 & 25/169\\
B & 19 & 1/6\\
C & 16 & 9/56\\
A,B & 31 & 1/7\\
A,C & 28 & 25/169\\
B,C & 31 & 81/529\\
A,B,C & 49 & 17/121\\
\bottomrule\end{longtable}
\endgroup

\begin{landscape}
\begingroup\footnotesize\setlength{\tabcolsep}{3pt}\renewcommand{\arraystretch}{1.22}
\begin{longtable}{p{.035\linewidth}p{.52\linewidth}p{.095\linewidth}p{.115\linewidth}p{.19\linewidth}}
\toprule
\textbf{ID} & \textbf{Ordered spectrum} & \textbf{Purity} & \textbf{Gap} & \textbf{Active faces}\\\midrule
\endfirsthead
\textbf{ID} & \textbf{Ordered spectrum} & \textbf{Purity} & \textbf{Gap} & \textbf{Active faces}\\\midrule
\endhead
1 & (3/11, 1/11, 1/11, 1/11, 1/11, 1/11, 1/11, 1/11, 1/11) & 17/121 & 0 & 2, 3, 4, 5, 6, 7, 8, 10\\
2 & (1/4, 1/6, 1/12, 1/12, 1/12, 1/12, 1/12, 1/12, 1/12) & 5/36 & 7/4356 & 3, 4, 5, 6, 7, 8, 10, 11\\
3 & (5/22, 2/11, 1/11, 1/11, 1/11, 1/11, 1/11, 1/11, 1/22) & 3/22 & 1/242 & 3, 4, 5, 6, 7, 10, 11, 12\\
4 & (13/64, 13/64, 3/32, 3/32, 3/32, 3/32, 3/32, 3/32, 1/32) & 279/2048 & 1057/247808 & 1, 3, 4, 5, 6, 7, 11, 12\\
5 & (1/6, 1/6, 1/6, 1/6, 1/9, 1/18, 1/18, 1/18, 1/18) & 11/81 & 46/9801 & 1, 2, 3, 6, 7, 8, 10, 11\\
6 & (3/19, 3/19, 3/19, 3/19, 3/19, 1/19, 1/19, 1/19, 1/19) & 49/361 & 208/43681 & 1, 2, 3, 4, 6, 7, 8, 10\\
7 & (1/6, 1/6, 1/6, 1/6, 1/10, 1/15, 1/15, 1/15, 1/30) & 61/450 & 269/54450 & 1, 2, 3, 6, 7, 10, 11, 12\\
8 & (1/6, 1/6, 1/6, 1/6, 1/13, 1/13, 1/13, 1/13, 1/39) & 206/1521 & 931/184041 & 1, 2, 3, 5, 6, 7, 11, 12\\
9 & (1/4, 1/8, 1/8, 1/12, 1/12, 1/12, 1/12, 1/12, 1/12) & 13/96 & 59/11616 & 2, 4, 5, 6, 7, 8, 10, 11\\
10 & (5/24, 5/24, 1/12, 1/12, 1/12, 1/12, 1/12, 1/12, 1/12) & 13/96 & 59/11616 & 1, 3, 4, 5, 6, 7, 8, 11\\
11 & (1/6, 1/6, 1/6, 1/6, 1/12, 1/12, 1/12, 1/24, 1/24) & 13/96 & 59/11616 & 1, 2, 3, 5, 6, 8, 10, 11, 12\\
12 & (1/4, 1/10, 1/10, 1/10, 1/10, 1/10, 1/10, 1/10, 1/20) & 27/200 & 133/24200 & 2, 3, 4, 5, 6, 7, 10, 12\\
13 & (1/5, 1/5, 1/10, 1/10, 1/10, 1/10, 1/10, 1/20, 1/20) & 27/200 & 133/24200 & 1, 3, 4, 5, 6, 8, 10, 11, 12\\
14 & (1/6, 1/6, 1/6, 1/6, 1/12, 1/12, 1/15, 1/15, 1/30) & 27/200 & 133/24200 & 1, 2, 3, 5, 7, 10, 11, 12\\
15 & (5/32, 5/32, 5/32, 5/32, 5/32, 1/16, 1/16, 1/16, 1/32) & 69/512 & 355/61952 & 1, 2, 3, 4, 6, 7, 10, 12\\
16 & (1/5, 1/5, 1/10, 1/10, 1/10, 1/10, 2/25, 2/25, 1/25) & 84/625 & 461/75625 & 1, 3, 4, 5, 7, 10, 11, 12\\
17 & (1/6, 1/6, 1/6, 1/6, 1/12, 1/12, 1/18, 1/18, 1/18) & 29/216 & 163/26136 & 1, 2, 3, 5, 7, 8, 10, 11\\
18 & (1/6, 1/6, 1/6, 5/36, 5/36, 1/18, 1/18, 1/18, 1/18) & 29/216 & 163/26136 & 1, 2, 4, 6, 7, 8, 10, 11\\
19 & (1/5, 1/5, 1/10, 1/10, 1/10, 1/10, 1/15, 1/15, 1/15) & 2/15 & 13/1815 & 1, 3, 4, 5, 7, 8, 10, 11\\
20 & (1/6, 1/6, 1/6, 1/6, 1/15, 1/15, 1/15, 1/15, 1/15) & 2/15 & 13/1815 & 1, 2, 3, 5, 6, 7, 8, 11\\
21 & (1/6, 1/6, 1/6, 2/15, 2/15, 1/15, 1/15, 1/15, 1/30) & 2/15 & 13/1815 & 1, 2, 4, 6, 7, 10, 11, 12\\
22 & (5/26, 5/26, 3/26, 3/26, 3/26, 1/13, 1/13, 1/13, 1/26) & 45/338 & 301/40898 & 1, 3, 4, 6, 7, 10, 11, 12\\
23 & (5/26, 2/13, 2/13, 2/13, 1/13, 1/13, 1/13, 1/13, 1/26) & 45/338 & 301/40898 & 2, 3, 5, 6, 7, 10, 11, 12\\
24 & (2/13, 2/13, 2/13, 2/13, 2/13, 1/13, 1/13, 1/26, 1/26) & 45/338 & 301/40898 & 1, 2, 3, 4, 6, 8, 10, 12\\
25 & (3/16, 3/16, 1/8, 1/8, 1/8, 1/16, 1/16, 1/16, 1/16) & 17/128 & 119/15488 & 1, 3, 4, 6, 7, 8, 10, 11\\
26 & (3/14, 1/7, 1/7, 1/7, 1/14, 1/14, 1/14, 1/14, 1/14) & 13/98 & 93/11858 & 2, 3, 5, 6, 7, 8, 10, 11\\
27 & (5/22, 3/22, 3/22, 1/11, 1/11, 1/11, 1/11, 1/11, 1/22) & 16/121 & 1/121 & 2, 4, 5, 6, 7, 10, 11, 12\\
28 & (1/6, 1/6, 1/6, 1/8, 1/8, 1/12, 1/12, 1/24, 1/24) & 19/144 & 149/17424 & 1, 2, 4, 6, 8, 10, 11, 12\\
29 & (1/6, 1/6, 1/6, 5/51, 5/51, 5/51, 5/51, 5/51, 1/102) & 38/289 & 315/34969 & 1, 2, 4, 5, 6, 7, 11, 12\\
30 & (1/6, 1/6, 1/6, 7/66, 7/66, 7/66, 7/66, 5/132, 5/132) & 127/968 & 9/968 & 1, 2, 4, 5, 6, 8, 11, 12\\
31 & (3/22, 3/22, 3/22, 3/22, 3/22, 3/22, 3/22, 1/44, 1/44) & 127/968 & 9/968 & 1, 2, 3, 4, 5, 6, 8, 12\\
32 & (1/6, 1/6, 1/6, 1/9, 1/9, 1/9, 1/12, 1/24, 1/24) & 113/864 & 1015/104544 & 1, 2, 4, 5, 8, 10, 11, 12\\
33 & (1/6, 1/6, 1/6, 1/9, 1/9, 1/9, 1/15, 1/15, 1/30) & 88/675 & 827/81675 & 1, 2, 4, 5, 7, 10, 11, 12\\
34 & (3/19, 3/19, 3/19, 2/19, 2/19, 2/19, 2/19, 2/19, 0) & 47/361 & 450/43681 & 1, 2, 4, 5, 6, 7, 9, 12\\
35 & (1/7, 1/7, 1/7, 1/7, 1/7, 1/7, 1/14, 1/28, 1/28) & 51/392 & 493/47432 & 1, 2, 3, 4, 5, 8, 10, 12\\
36 & (1/5, 3/20, 3/20, 1/10, 1/10, 1/10, 1/10, 1/20, 1/20) & 13/100 & 127/12100 & 2, 4, 5, 6, 8, 10, 11, 12\\
37 & (3/20, 3/20, 3/20, 3/20, 1/10, 1/10, 1/10, 1/10, 0) & 13/100 & 127/12100 & 1, 2, 3, 5, 6, 7, 9, 12\\
38 & (1/7, 1/7, 1/7, 1/7, 1/7, 1/7, 2/35, 2/35, 1/35) & 159/1225 & 1586/148225 & 1, 2, 3, 4, 5, 7, 10, 12\\
39 & (2/9, 1/9, 1/9, 1/9, 1/9, 1/9, 1/9, 1/18, 1/18) & 7/54 & 71/6534 & 2, 3, 4, 5, 6, 8, 10, 12\\
40 & (1/6, 1/6, 1/6, 1/9, 1/9, 1/9, 1/18, 1/18, 1/18) & 7/54 & 71/6534 & 1, 2, 4, 5, 7, 8, 10, 11\\
41 & (1/6, 1/6, 1/9, 1/9, 1/9, 1/9, 1/9, 1/9, 0) & 7/54 & 71/6534 & 1, 3, 4, 5, 6, 7, 9, 12\\
42 & (1/7, 1/7, 1/7, 1/7, 1/7, 1/7, 1/21, 1/21, 1/21) & 19/147 & 200/17787 & 1, 2, 3, 4, 5, 7, 8, 10\\
43 & (1/7, 1/7, 1/7, 1/7, 1/7, 2/21, 2/21, 2/21, 0) & 19/147 & 200/17787 & 1, 2, 3, 4, 6, 7, 9, 12\\
44 & (2/15, 2/15, 2/15, 2/15, 2/15, 2/15, 2/15, 1/15, 0) & 29/225 & 316/27225 & 1, 2, 3, 4, 5, 6, 9, 12\\
45 & (3/22, 3/22, 3/22, 3/22, 3/22, 3/22, 1/11, 1/11, 0) & 31/242 & 3/242 & 1, 2, 3, 4, 5, 7, 9, 12\\
46 & (3/17, 2/17, 2/17, 2/17, 2/17, 2/17, 2/17, 2/17, 0) & 37/289 & 436/34969 & 2, 3, 4, 5, 6, 7, 9, 12\\
47 & (1/6, 1/6, 1/6, 1/12, 1/12, 1/12, 1/12, 1/12, 1/12) & 1/8 & 15/968 & 1, 2, 4, 5, 6, 7, 8, 11\\
48 & (1/8, 1/8, 1/8, 1/8, 1/8, 1/8, 1/8, 1/8, 0) & 1/8 & 15/968 & 1, 2, 3, 4, 5, 6, 7, 9\\
49 & (1/9, 1/9, 1/9, 1/9, 1/9, 1/9, 1/9, 1/9, 1/9) & 1/9 & 32/1089 & 1, 2, 3, 4, 5, 6, 7, 8\\
\bottomrule\end{longtable}
\endgroup
\end{landscape}
\section{All fixed-cone families and uniform sign certificates}\label{app:C}
The first table gives the primitive rays of the four-cut cone in the order $I(d,k)$ of Sec.~VI~A. The triples $T$ and $N$ list coefficients of $(d,k,1)$. The reproduction package contains the two generator lists in \path{cone_4.json} and \path{cone_5.json}, including the 85 rays of the five-cut cone. The exact checker recomputes both sets.

\begingroup\footnotesize\setlength{\tabcolsep}{3pt}\renewcommand{\arraystretch}{1.22}
\begin{longtable}{p{.055\linewidth}p{.41\linewidth}p{.20\linewidth}p{.20\linewidth}}
\toprule
\textbf{ID} & \textbf{Primitive ray z} & \textbf{T} & \textbf{N}\\\midrule
\endfirsthead
\textbf{ID} & \textbf{Primitive ray z} & \textbf{T} & \textbf{N}\\\midrule
\endhead
1 & (0,0,0,0,0,0,0,0,1) & (1,0,0) & (1,0,0)\\
2 & (0,0,0,0,0,0,0,1,0) & (1,0,-1) & (1,0,-1)\\
3 & (0,0,0,0,0,0,1,1,0) & (2,0,-3) & (4,0,-7)\\
4 & (0,0,0,0,0,0,5,0,1) & (6,0,-10) & (36,0,-70)\\
5 & (0,0,0,0,0,1,0,2,0) & (3,0,-5) & (9,0,-19)\\
6 & (0,0,0,0,0,2,0,0,1) & (3,0,-6) & (9,0,-24)\\
7 & (0,0,0,0,0,2,1,0,1) & (4,0,-8) & (16,0,-42)\\
8 & (0,0,0,0,0,3,0,1,1) & (5,0,-10) & (25,0,-66)\\
9 & (0,0,0,0,1,0,0,2,0) & (3,0,-6) & (9,0,-24)\\
10 & (0,0,0,0,2,0,1,0,1) & (4,0,-10) & (16,0,-54)\\
11 & (0,0,0,0,3,1,0,0,2) & (6,0,-15) & (36,0,-123)\\
12 & (0,0,0,0,5,1,0,2,2) & (10,0,-25) & (100,0,-339)\\
13 & (0,0,0,0,9,0,0,0,5) & (14,0,-36) & (196,0,-684)\\
14 & (0,0,0,0,16,0,0,7,5) & (28,0,-71) & (784,0,-2679)\\
15 & (0,0,0,1,0,0,0,2,0) & (3,0,-7) & (9,0,-29)\\
16 & (0,0,0,1,0,1,1,0,1) & (4,0,-10) & (16,0,-56)\\
17 & (0,0,0,3,0,5,0,0,4) & (12,0,-30) & (144,0,-510)\\
18 & (0,0,0,5,0,7,0,4,4) & (20,0,-50) & (400,0,-1406)\\
19 & (0,0,0,9,0,0,0,0,7) & (16,0,-45) & (256,0,-1035)\\
20 & (0,0,0,14,0,0,17,0,9) & (40,0,-104) & (1600,0,-5810)\\
21 & (0,0,0,16,0,0,0,17,3) & (36,0,-97) & (1296,0,-4871)\\
22 & (0,0,1,0,0,0,0,0,1) & (1,1,0) & (1,3,0)\\
23 & (0,0,1,0,0,0,0,2,0) & (2,1,-2) & (4,5,-4)\\
24 & (0,0,1,0,0,2,0,1,1) & (4,1,-7) & (16,9,-39)\\
25 & (0,0,3,0,0,0,0,3,1) & (4,3,-3) & (16,33,-15)\\
26 & (0,0,3,0,0,1,0,0,3) & (4,3,-3) & (16,33,-21)\\
27 & (0,0,3,0,0,7,0,0,5) & (12,3,-21) & (144,81,-357)\\
28 & (0,0,3,3,0,0,0,0,5) & (8,3,-15) & (64,57,-195)\\
29 & (0,0,4,0,0,6,5,0,5) & (16,4,-28) & (256,144,-618)\\
30 & (0,0,6,0,0,0,3,0,5) & (8,6,-6) & (64,132,-78)\\
31 & (0,0,6,0,3,0,0,0,7) & (10,6,-12) & (100,156,-204)\\
32 & (0,0,7,0,0,0,11,0,5) & (16,7,-22) & (256,273,-462)\\
33 & (0,0,8,0,0,0,0,11,1) & (12,8,-11) & (144,256,-143)\\
34 & (0,1,0,0,0,0,0,2,0) & (2,0,0) & (4,0,6)\\
35 & (0,1,0,0,0,1,0,0,1) & (2,0,-1) & (4,0,1)\\
36 & (0,3,0,0,0,0,0,0,2) & (2,0,6) & (4,0,42)\\
37 & (0,4,0,0,0,0,0,3,1) & (4,0,5) & (16,0,81)\\
38 & (0,4,0,0,0,2,3,0,3) & (8,0,-4) & (64,0,22)\\
39 & (0,5,0,0,0,4,0,3,3) & (10,0,-5) & (100,0,31)\\
40 & (0,7,0,0,0,0,6,0,4) & (10,0,2) & (100,0,210)\\
41 & (1,0,0,0,0,0,0,2,0) & (2,0,-1) & (4,0,1)\\
42 & (1,0,0,0,1,0,0,0,1) & (2,0,-3) & (4,0,-7)\\
43 & (1,0,0,0,2,0,0,1,1) & (4,0,-8) & (16,0,-42)\\
44 & (1,1,0,0,0,0,1,0,1) & (2,0,1) & (4,0,11)\\
45 & (2,0,0,0,0,0,0,0,1) & (1,0,2) & (1,0,8)\\
46 & (2,0,0,0,0,0,1,0,1) & (2,0,0) & (4,0,6)\\
47 & (2,1,0,0,0,0,0,1,1) & (2,0,3) & (4,0,23)\\
48 & (3,0,0,0,0,0,0,1,1) & (2,0,2) & (4,0,18)\\
49 & (3,0,1,0,0,0,2,0,2) & (4,1,-1) & (16,9,15)\\
50 & (3,0,3,0,0,0,0,0,4) & (4,3,3) & (16,33,51)\\
51 & (3,1,0,0,0,0,0,0,2) & (2,0,5) & (4,0,37)\\
52 & (4,0,0,2,0,0,3,0,3) & (8,0,-12) & (64,0,-114)\\
53 & (5,0,0,1,0,0,0,0,3) & (4,0,0) & (16,0,30)\\
54 & (5,0,1,0,0,0,0,2,2) & (4,1,3) & (16,9,63)\\
55 & (7,0,0,2,0,0,0,3,3) & (8,0,-6) & (64,0,-6)\\
56 & (7,0,1,0,0,0,0,0,4) & (4,1,7) & (16,9,119)\\
\bottomrule\end{longtable}
\endgroup
The next table lists the coefficients of the minimum polynomial $p(27+t)$ in increasing powers of $t$ for Lemma~6. The label S denotes nonnegative coefficients. A constant row is independent of $k$. The left and stationary rows take $k=3$ and $k=k_0(d)$, respectively. The interval test column refers to Eqs.~(1) and~(2) of the main text. Every row covers $d\ge27$. The checker also examines endpoints and interior stationary points for zeros.

\begin{landscape}
\begingroup\footnotesize\setlength{\tabcolsep}{3pt}\renewcommand{\arraystretch}{1.22}
\begin{longtable}{r l l l l l p{0.27\linewidth}}
\toprule
\textbf{Ray} & \textbf{Mode} & \textbf{Dimension interval} & \textbf{Type} & \textbf{Slope} & \textbf{Interval test} & \textbf{Nonnegative coefficients}\\\midrule
\endfirsthead
\textbf{Ray} & \textbf{Mode} & \textbf{Dimension interval} & \textbf{Type} & \textbf{Slope} & \textbf{Interval test} & \textbf{Nonnegative coefficients}\\\midrule
\endhead
1 & constant & [27,infinity] & S & -- & B=b=0 & (729,54,1)\\
2 & constant & [27,infinity] & S & -- & B=b=0 & (468,44,1)\\
3 & constant & [27,infinity] & S & -- & B=b=0 & (1593,164,4)\\
4 & constant & [27,infinity] & S & -- & B=b=0 & (13104,1424,36)\\
5 & constant & [27,infinity] & S & -- & B=b=0 & (3600,368,9)\\
6 & constant & [27,infinity] & S & -- & B=b=0 & (3321,354,9)\\
7 & constant & [27,infinity] & S & -- & B=b=0 & (5760,624,16)\\
8 & constant & [27,infinity] & S & -- & B=b=0 & (9081,978,25)\\
9 & constant & [27,infinity] & S & -- & B=b=0 & (3321,354,9)\\
10 & constant & [27,infinity] & S & -- & B=b=0 & (4788,576,16)\\
11 & constant & [27,infinity] & S & -- & B=b=0 & (11097,1308,36)\\
12 & constant & [27,infinity] & S & -- & B=b=0 & (30249,3612,100)\\
13 & constant & [27,infinity] & S & -- & B=b=0 & (57348,6984,196)\\
14 & constant & [27,infinity] & S & -- & B=b=0 & (229401,27984,784)\\
15 & constant & [27,infinity] & S & -- & B=b=0 & (3060,340,9)\\
16 & constant & [27,infinity] & S & -- & B=b=0 & (5220,592,16)\\
17 & constant & [27,infinity] & S & -- & B=b=0 & (48276,5376,144)\\
18 & constant & [27,infinity] & S & -- & B=b=0 & (131796,14848,400)\\
19 & constant & [27,infinity] & S & -- & B=b=0 & (78489,9144,256)\\
20 & constant & [27,infinity] & S & -- & B=b=0 & (496944,58000,1600)\\
21 & constant & [27,infinity] & S & -- & B=b=0 & (384489,46096,1296)\\
22 & stationary & [27,infinity] & S & 1/3 & $(1)$ & (0,0,0)\\
23 & stationary & [27,infinity] & S & 2/9 & $(1)$ & (1296,144,32/9)\\
24 & stationary & [27,infinity] & S & 0 & $(1)$ & (6480,672,16)\\
25 & stationary & [27,infinity] & S & 8/27 & $(1)$ & (2592,336,80/9)\\
26 & stationary & [27,infinity] & S & 8/27 & $(1)$ & (3888,384,80/9)\\
27 & stationary & [27,infinity] & S & 0 & $(1)$ & (59616,6096,144)\\
28 & stationary & [27,infinity] & S & 4/27 & $(1)$ & (25920,2640,560/9)\\
29 & stationary & [27,infinity] & S & 0 & $(1)$ & (102384,10704,256)\\
30 & stationary & [27,infinity] & S & 8/27 & $(1)$ & (14256,1488,320/9)\\
31 & stationary & [27,infinity] & S & 7/27 & $(1)$ & (33696,3360,704/9)\\
32 & stationary & [27,infinity] & S & 4/21 & $(1)$ & (89424,9792,240)\\
33 & stationary & [27,infinity] & S & 5/18 & $(1)$ & (27432,3704,896/9)\\
34 & constant & [27,infinity] & S & -- & B=b=0 & (1620,168,4)\\
35 & constant & [27,infinity] & S & -- & B=b=0 & (1737,172,4)\\
36 & constant & [27,infinity] & S & -- & B=b=0 & (0,96,4)\\
37 & constant & [27,infinity] & S & -- & B=b=0 & (4113,576,16)\\
38 & constant & [27,infinity] & S & -- & B=b=0 & (26496,2704,64)\\
39 & constant & [27,infinity] & S & -- & B=b=0 & (42129,4252,100)\\
40 & constant & [27,infinity] & S & -- & B=b=0 & (37296,4080,100)\\
41 & constant & [27,infinity] & S & -- & B=b=0 & (1737,172,4)\\
42 & constant & [27,infinity] & S & -- & B=b=0 & (1593,164,4)\\
43 & constant & [27,infinity] & S & -- & B=b=0 & (5760,624,16)\\
44 & constant & [27,infinity] & S & -- & B=b=0 & (1521,164,4)\\
45 & constant & [27,infinity] & S & -- & B=b=0 & (9,26,1)\\
46 & constant & [27,infinity] & S & -- & B=b=0 & (1620,168,4)\\
47 & constant & [27,infinity] & S & -- & B=b=0 & (945,140,4)\\
48 & constant & [27,infinity] & S & -- & B=b=0 & (1008,144,4)\\
49 & left & [27,infinity] & S & 0 & $(2)$ & (6516,672,16)\\
50 & stationary & [27,infinity] & S & 8/27 & $(1)$ & (2592,336,80/9)\\
51 & constant & [27,infinity] & S & -- & B=b=0 & (9,100,4)\\
52 & constant & [27,infinity] & S & -- & B=b=0 & (25920,2640,64)\\
53 & constant & [27,infinity] & S & -- & B=b=0 & (5184,624,16)\\
54 & left & [27,infinity] & S & 0 & $(2)$ & (4212,576,16)\\
55 & constant & [27,infinity] & S & -- & B=b=0 & (24948,2640,64)\\
56 & left & [27,infinity] & S & 0 & $(2)$ & (468,416,16)\\
\bottomrule\end{longtable}
\endgroup
\end{landscape}
\section{Reproduction and computational provenance}\label{app:D}
\textbf{Obtaining the code.} Download the complete source from \emph{Other formats} on the arXiv abstract page. In the extracted \path{anc/} directory run \texttt{python prepare.py} to copy the three TeX inputs from the parent directory and restore the proof fragments and archived logs. Then run \texttt{python check\_release.py} to verify the files against \path{SOURCE.sha256}. The commands below use this same directory.

Earlier Claude Code pre-reviews shared mathematical sources and sometimes the target values. They were neither blind nor independent of all common assumptions.

\subsection{Formal statement and coverage}
In the Lean project, the entry point \path{APPT/Main.lean}, theorem \path{complete_APPT_spectral_moments}, quantifies over every integer $n\ge3$ and every positive-semidefinite, trace-one complex matrix indexed by $\mathrm{Fin}\,3\times\mathrm{Fin}\,n$. Its APPT predicate is
\[
\forall U\in U(3n),\quad (U\rho U^*)^\Gamma\succeq0,
\qquad
(\rho^\Gamma)_{(a,b),(c,e)}=\rho_{(a,e),(c,b)}.
\]
APPT is not defined by the desired LMI conclusion. A formal spectral theorem and explicit unitary compressions derive the two boundary matrices, nonnegativity, descending order, normalization, moment identities and the diagonalizing unitary. Direct quantum arguments prove APPT of the first family and every required ratio-two member. Thus no unproved instance of Hildebrand's criterion is introduced as an axiom.

The cone proof starts with the nonnegative orthant and proves a general exact halfspace-clipping lemma. Retained generators and every positive--negative crossing combination are reconstructed as nonnegative rational combinations of the next list. The kernel checks the rational identities, and the clipping lemma proves generation for every real feasible vector. It proves generation by the 56 and 85 listed vectors. Minimality of these lists and the vertex counts are separate computational results. Spectral differences, interpolation over the middle position and normalization then give an actual convex decomposition of every admissible real spectrum; no decomposition or exhaustiveness hypothesis is passed to a final theorem. Strict convexity transfers the complete ray equality classification to spectra.

This first entry theorem covers the sharp APPT maxima for orders two through four and the characterization of equality by unitary orbits. The four-cut result is in \path{APPT/K4Maximum.lean} and \path{APPT/MomentFamilies.lean}. The one-matrix purity bound and uniqueness are in \path{APPT/PuritySpectrum.lean}. In \path{APPT/MomentUniqueness.lean}, \path{UniqueOrbit.unique_multiplicity} excludes ties and \path{UniqueOrbit.one_orbit} identifies a single maximizing orbit at each higher order. In \path{APPT/MomentSeparation.lean}, \path{Separate14.sharp} and \path{Separate14.separation} handle the exact thresholds and existence of three selectively detected inputs with NPT activation. Section~S6 gives the corresponding witness expectations.

For order five the second entry point is \path{APPT/FifthMain.lean}. The theorem \path{APPT.Fifth.complete_fifth_moment} starts from the same APPT predicate. It supplies a maximum, attainment, the two regimes, the orbit criterion and the existence of an NPT-producing unitary above threshold. The theorems \path{APPT.Fifth.unique_multiplicity} and \path{APPT.Fifth.one_orbit} prove uniqueness. The four-cut maximum is \path{APPT.Fifth.k4max}. In \path{APPT/FifthSeparation.lean}, \path{Separate23.sharp} and \path{Separate23.separation} prove the four exact thresholds and the existence of activatable states with the strict signs of Table~II. The proof terms choose diagonal matrices. The existential statement does not assert diagonality or separability. The all-$n$ extension by continuity is a paper proof. The file \path{controls/MomentOnset.lean} proves the comparison for arbitrary density matrices and the least $n$ for a fifth-only violation. Its theorem \path{MomentOnset.ceiling23_appt} expresses the S6.4 maximum and relative excess in terms of the four APPT maxima.

\subsection{Dependencies, replay and limits}
The project pins Lean 4.35.0 and mathlib commit \path{56a005855ea17e0b0958f73ec801ae140b0a1679}. Four modules adapt the Apache-2.0 trureturing library at commit \path{ab1259cb2539c9c72e2e27f329d1f421acc4a682}, under \path{D5/S3/Quantum/Entanglement/AbsolutePPT/}. Upstream work includes the necessary spectral reduction and attainability of the purity candidates. The earlier large-dimension argument in \path{UniformSpectralBound.lean} also uses the nine positions $1,2,k,d-5,\ldots,d$. Our four- and five-cut proofs use different generator lists. The same revision contains a separate all-dimension purity proof in \path{QutritQuditMaximumPurity}, which the present project does not import. Adaptations expose the moment identities, diagonalizing orbit and a general contraction argument. The cone generation, transfer to spectra and higher-moment proofs use these interfaces. The license, source hashes and adaptation diffs accompany the code.

From the package root run \texttt{python rerun.py -{}-python} for exact arithmetic. With the pinned Lean toolchain, run \texttt{python rerun.py -{}-lean} to build the local import closure and check \path{APPT/Audit.lean}. The audit tests the definitions of APPT and partial transpose, prints the theorem types and checks 23 axiom reports against the allowed set \texttt{propext}, \texttt{Classical.choice}, \texttt{Quot.sound}. After this build run \texttt{python run\_controls.py} for the extra declaration checks, positive and negative controls at $n=9,38$ and the S6.4 proofs. The release records which dependencies were cached and which project modules were built. The standard arithmetic command compares the stored \texttt{lrsgmp} outputs against the generator sets. The README gives commands to repeat the external enumeration.

The formalization derives the necessary inequalities and proves attainment directly. It does not formalize a general equivalence theorem of Hildebrand, the quantitative negativity estimates or the AS proofs. In particular, Kondra et al., Theorem~1, Eq.~(7), include equality in the ratio test. Our separate second-branch AS argument uses only its strict interior and closedness. That argument still depends on the external criterion. The related consequence for all four orders invokes Tran, Theorem~C, as specified in Sec.~VIII of the main text.

\section{Exact additional comparisons}
\subsection{Third and fourth moments}
{\small\begin{longtable}{r r l l}\toprule $n$ & $\alpha$ & Exact moment maximum & Unique APPT maximizer\\\midrule
3 & 3 & $35/1331$ & yes\\
3 & 4 & $89/14641$ & yes\\
4 & 3 & $19/1372$ & yes\\
4 & 4 & $23/9604$ & yes\\
5 & 3 & $41/4913$ & yes\\
5 & 4 & $95/83521$ & yes\\
6 & 3 & $11/2000$ & yes\\
6 & 4 & $49/80000$ & yes\\
7 & 3 & $47/12167$ & yes\\
7 & 4 & $101/279841$ & yes\\
8 & 3 & $25/8788$ & yes\\
8 & 4 & $1/4394$ & yes\\
9 & 3 & $53/24389$ & yes\\
9 & 4 & $107/707281$ & yes\\
10 & 3 & $7/4096$ & yes\\
10 & 4 & $55/524288$ & yes\\
11 & 3 & $59/42875$ & yes\\
11 & 4 & $113/1500625$ & yes\\
12 & 3 & $31/27436$ & yes\\
12 & 4 & $29/521284$ & yes\\
13 & 3 & $65/68921$ & yes\\
13 & 4 & $119/2825761$ & yes\\
14 & 4 & $61/1874048$ & yes\\
15 & 4 & $125/4879681$ & yes\\
16 & 4 & $8/390625$ & yes\\
17 & 4 & $131/7890481$ & yes\\
18 & 4 & $67/4917248$ & yes\\
19 & 4 & $137/12117361$ & yes\\
20 & 4 & $35/3694084$ & yes\\
21 & 4 & $11/1373125$ & yes\\
22 & 4 & $73/10690688$ & yes\\
\bottomrule\end{longtable}}
\section{All-dimension higher-moment certificate}\label{app:moments}
For each of the 56 four-cut generators and every integer $\alpha\ge1$, set $s_j=\sum_{i=j}^9z_i$. The numerator coefficients are
\[
a_\alpha=s_4^\alpha,\quad b_\alpha=s_3^\alpha-s_4^\alpha,\quad
c_\alpha=s_1^\alpha+s_2^\alpha-2s_3^\alpha-5s_4^\alpha+\sum_{j=5}^9s_j^\alpha.
\]
This identity follows from the nine block lengths and is valid for all $d,k$ in the specified domain, not by extrapolation from checks. The implementation additionally compares it to expanded spectra in 25760 exact checks. 
\subsection{One affine comparison per competing row and order}
The certificate for the proof in the main text fits in the following rules. Number the generators as in S2, put $(A,B,C)=(a_1,b_1,c_1)$ and use the constants $\gamma_p,D_p$ in the main proof. In the initial ranges loop over each $n=3,\ldots,n_p-1$, each row and each integer $k=3,\ldots,3n-6$. Evaluate
\[
 \Delta=(d+3^p-1)(Ad+Bk+C)^p-(d+2)^p(a_p d+b_p k+c_p).
\]
Check $\Delta=0$ for row 45 and $\Delta>0$ otherwise. Repeating the constant rows at every $k$ gives $56\sum_{n=3}^{n_p-1}(3n-8)$ comparisons, hence $9856,33040,101920$ for $p=3,4,5$, respectively.

For the unbounded regimes omit row 22 and use $L=A$ unless specified below.
\begin{center}
\begin{tabular}{c|rrrrrrrrr}
\toprule
Row & 25&26&30&31&33&45&50&51&56\\
\midrule
$L$ for $p=3$ &5&5&10&11&13&$16/15$&5&$15/7$&$13/3$\\
\bottomrule
\end{tabular}
\end{center}
For $p=4,5$ use $L=A+1/2$ on rows $25,26,30,33,50$, with the single override $L=9$ on row 30 at $p=4$. For each order and each of the 55 rows put $H=\gamma_p L^{p-1}$ and evaluate
\[
 X=H[pA-(p-1)L]-a_p,\quad Y=HpB-b_p,\quad Z=HpC-c_p .
\]
The checks are $XD_p+3Y+Z>0$, $XD_p+(D_p-6)Y+Z>0$, $X\ge0$, $X+Y\ge0$. These rational inequalities and the interval endpoints in the main proof are sufficient for the entire infinite range. The routine \path{reproduce/tangent_check.py} reads S2 directly, checks all 165 comparisons and the initial ranges, then compares the fifth-order affine data with the Lean files. It also rejects a missing row, an extra row and an invalid tangent. In Lean, the fifth-order lower comparison uses $k=\lceil d/5\rceil$ in the same interval, since $d/5\le k\le d/5+1\le2d/9$ for $d\ge114$. Its proof of the upper comparison factors the tangent remainder by $(T-Ld)^2$.

\subsection{A second comparison for orders three and four}
The original residue-class certificate below is also the route taken in the Lean proofs of orders three and four. For $B>0$ the unclipped stationary point for the normalized moment is
\[
k_0(d)=\frac{(b_\alpha A-\alpha B a_\alpha)d+b_\alpha C-\alpha B c_\alpha}
{(\alpha-1)B b_\alpha}.
\]
Clipping is validated on the whole half-line: a stationary mode with slope $s$ and intercept $u$ requires $0\le s\le1$, $3\le sd_0+u\le d_0-6$; a left mode requires $s\le0$ and $sd_0+u\le3$; a right mode requires $s\ge1$ and $sd_0+u\ge d_0-6$. These endpoint and slope conditions imply the corresponding inequalities for every $d\ge d_0$.

For $\alpha=3$ take $\ell=7$, and for $\alpha=4$ take $\ell=15$. Each residue is represented by exactly one $n_0\in\{64,\ldots,64+\ell-1\}$. Put $n=n_0+\ell t$ and $d=3n$. A feasible comparison multiplicity is $K(t)=K_0+qt$, where $q=6$ or $11$ respectively. $K_0$ is chosen from the neighboring integers of $k_*(\alpha)$ at $d=3n_0$. The checker proves $3\le K(t)\le d-6$ from the two endpoint inequalities and slopes; optimality of this comparison member is not assumed. For every other ray set $U(t)=N_\alpha(d,k_0^{\rm clip})$ and $D(t)=T(d,k_0^{\rm clip})>0$. The certificate records all coefficients of
\[
\big[d+(2^\alpha-1)K(t)\big]D(t)^\alpha-U(t)[d+K(t)]^\alpha.
\]
All are nonnegative and the constant coefficient is strictly positive in each of $55(7+15)=1210$ cases. This is a strict upper-envelope comparison, so it excludes those rays for every integer $n\ge64$. The certificate stores all 122 finite comparisons below 64 as well. The integer maximum on ray 22 is found by clipping $k_*$ and comparing its two neighboring integers. The coprimality argument in the main proof excludes tied maxima.

The consumer \texttt{v6\_t03\_check.py} uses the four-cut generator file and checks the printed S2 table against it. It derives coefficients independently of the producer by telescoping $\sum_j I_j(s_j^\alpha-s_{j+1}^\alpha)$, using $s_{10}=0$. It verifies the polynomial identities, complete residue coverage, all intervals, candidate feasibility, the coefficient signs and all finite cases. Negative controls alter the coverage, slope, polynomial, multiplicity, residue, maximum or equality list. Each mutation must change the input and fail for the intended reason.

The four-cut argument has a limitation for purity. At $\alpha=2,n=8$, ray 51 gives the spectrum $(6,3,2^{22})/53$ and purity $133/2809>8/169$. The latter is the maximum of the two candidate families there. This spectrum fails APPT and is removed by the fifth cut. No conclusion for powers above five is inferred from these certificates.

The producer and consumer use separate coefficient constructions. Both originated in the same Codex-assisted derivation and share the same mathematical reduction.

\section{Moment comparisons and activation examples}
\subsection{Spectra in Fig.~2}
Figure~2 compares spectra in $3\otimes9$ and shows the four transitions. The two spectra satisfy
\[
L_1(\lambda_A)=L_2(\lambda_A)=\frac1{36}(3I_3-J_3),\qquad
L_1(\lambda_B)=L_2(\lambda_B)=\frac1{29}
\begin{pmatrix}2&-2&0\\-2&2&0\\0&0&2\end{pmatrix}.
\]
Their respective PSD invariants are $(1/6,1/144,0)$ and $(6/29,8/841,0)$. The exact moment differences underlying the visual comparison are
\[
P(\lambda_A)-P(\lambda_B)=\frac1{20184},\quad
\sum_i(\lambda_{B,i}^3-\lambda_{A,i}^3)=\frac{15431}{63216288},\quad
\sum_i(\lambda_{B,i}^4-\lambda_{A,i}^4)=\frac{402095}{7333089408}.
\]
For the fifth moment $m_5(\lambda_B)-m_5(\lambda_A)=554943875/68901708077568$. The figure covers $3\le n\le42$. The purity data use the 85-ray five-cut relaxation and orders three through five use the 56-ray four-cut relaxation. The 160 exact comparisons check the plotted points. At $n=9$ the purity relaxation ties on two spectra, of which only the displayed $\lambda_A$ is APPT. The all-dimension statements follow from the separate proofs in the main text.

\subsection{Three inputs in dimension 42}
Take diagonal states in a product basis with spectra
\[
 \frac{(401^{14},200^{28})}{11214},\qquad
 \frac{(401^{12},200^{30})}{10812},\qquad
 \frac{(601,200^{41})}{8801}.
\]
Here exponents denote multiplicities. For a row with larger entry $x$, smaller entry $y$ and multiplicity $k$, the moment is $kx^p+(42-k)y^p$. Subtracting the corresponding sharp threshold gives the following signed gaps.
\begin{center}\small
\renewcommand{\arraystretch}{1.65}
\begin{tabular}{rccc}\toprule
$k$ & $m_2-M_2$ & $m_3-M_3$ & $m_4-M_4$\\
\midrule
14 & $\frac{535}{23953104}$ & $-\frac{90191}{75546592947}$ & $-\frac{22299060722107}{3266779907560143744}$\\
12 & $-\frac{3781}{272765136}$ & $\frac{48816215}{25594293073392}$ & $-\frac{211135812750365}{33345991747522624896}$\\
1 & $-\frac{8238291}{8675251312}$ & $-\frac{3554829659}{5963549622315948}$ & $\frac{1456922402081987}{11243688215951055083648}$\\
\bottomrule
\end{tabular}
\end{center}
For $v=(1,1,1)$ in the first two rows, $v^TL_1v/(2\|v\|^2)=2y-x$. For $v=(1,1,0)$ in the last row it equals $(3y-x)/2$. This gives $-1/11214$, $-1/10812$ and $-1/17602$ after the same basis rearrangement as in Proposition~1. The explicit operation depends on the input eigenbasis.

\subsection{Four inputs in dimension 69}
For $n=23$, the exact thresholds in increasing order of the power are
\[
  (M_2,M_3,M_4,M_5)=
  \left(\frac3{184},\frac{209}{704969},\frac{81}{13675204},\frac{311}{1804229351}\right).
\]
Write $M_p=A/B$ in lowest terms. For the diagonal input with $k$ entries $u/T$ and $69-k$ entries $200/T$, the sign in Table~II is the sign of the integer
\[
  B\big(k u^p+(69-k)200^p\big)-A T^p,\qquad T=ku+(69-k)200 .
\]
\begin{center}
\begin{tabular}{rrr cccc c}
\toprule
$k$ & $u$ & $T$ & $p=2$ & $3$ & $4$ & $5$ & $\operatorname{Tr}(W_v\sigma)$\\
\midrule
23 & 401 & 18423 & $+$ & $-$ & $-$ & $-$ & $-1/18423$\\
20 & 401 & 17820 & $-$ & $+$ & $-$ & $-$ & $-1/17820$\\
17 & 401 & 17217 & $-$ & $-$ & $+$ & $-$ & $-1/17217$\\
1  & 601 & 14201 & $-$ & $-$ & $-$ & $+$ & $-1/28402$\\
\bottomrule
\end{tabular}
\end{center}
As in dimension 42, the expectations follow from $(400-u)/T$ for $v=(1,1,1)$ in the first three rows and $(600-u)/(2T)$ for $v=(1,1,0)$ in the last. All sixteen rational moment gaps and the plotted values are written to \path{four_orders.json} by the arithmetic suite. The test signs use exact values. No assumption about experimental resolution enters the classification.

For the last row, Eq.~(N) of Section~IV in the main text gives a strictly positive bound $B_5$ from the fifth moment alone. In particular
\[
 \frac{239}{10^7}< B_5 <\frac{240}{10^7}.
\]
The inequalities follow by comparing $(1+69b)^5$ at both rational endpoints $b$ to the ratio in Eq.~(N). For comparison, the actual negativity after rearrangement is $1/28402$. In each row the three-dimensional compression of the partial transpose has exactly one negative eigenvalue, equal to the listed expectation. The restriction to the orthogonal complement of that subspace is diagonal and nonnegative. For the first three rows the compression has eigenvalues $2y-x,(x+y)/2,(x+y)/2$, and for the final row they are $(3y-x)/2,(x+y)/2,y$, where $x=u/T$, $y=200/T$.

The polynomial inequality in Section~IV is sharp on these examples if all moments up to the successful order are used. At a shift equal to the absolute value of the displayed expectation, the shifted spectrum returns to the corresponding optimizer. For every smaller nonnegative shift the ratio $(x+s)/(y+s)$ is strictly larger, so the moment still exceeds the threshold by the positive derivative in Section~IV. The exact checker constructs each rearranged matrix, verifies its partial transpose, and checks these bounds with rational arithmetic.

\subsection{When can the fifth test add information?}
For $d=3n$ define $G_j(t)=(d-1+t^j)/(d-1+t)^j$, the moment of a spectrum proportional to $(t,1^{d-1})$. For any density matrix and any $t\ge3$,
\[
       m_4\le G_4(t) \quad\Longrightarrow\quad m_5\le G_5(t).
\]
This is a special case of the sharp norm comparison of Sakai and Iwata (Lemma~1 and Theorem~1, Eq.~(246), \href{https://arxiv.org/abs/1605.00019v2}{arXiv:1605.00019v2}). See also Berry and Sanders, \href{https://arxiv.org/abs/quant-ph/0305059v3}{\emph{Bounds on general entropy measures}}, Theorem~1, applied at fixed fourth moment with $f(x)=x^5$ and $g(x)=x^4$. Here is a direct proof.

Write $y_i=(d-1+t)\lambda_i$, $R_j(y)=y^j-1-j(y-1)$ and $D(y)=y^2+2y+3$. Since $\sum_i y_i=d+t-1$, the inequality $m_j\le G_j(t)$ is equivalent to $\sum_i R_j(y_i)\le R_j(t)$. Now $R_4(y)=(y-1)^2D(y)\ge0$ for $y\ge0$. Thus each $R_4(y_i)\le R_4(t)$, forcing $y_i\le t$ since $R_4$ increases strictly above one. The identity
\[
\begin{aligned}
 &(tD(t)+4)R_4(y)-D(t)R_5(y)\\
 &\quad=(t-y)(y-1)^2
 \big[t^2(y^2+2y+3)+2t(y+1)^2+3y^2+2y+1\big]
\end{aligned}
\]
is nonnegative on $[0,t]$ and vanishes exactly at $y=1,t$. Summing gives the asserted inequality. Taking $t=3$ rules out a fifth-only violation for $3\le n\le22$. At $n=23$, Table~II supplies the converse example.

\textbf{Sharp margin at $n=23$.} Set $d=69$. Let $t_0>3$ solve $G_4(t_0)=81/13675204=M_4(23)$. The derivative in Sec.~IV of the main text with $k=1$ gives strict increase of each $G_j$ for $j>1$ and $t>1$. Integer cross multiplication gives
\[
  t_-=\frac{3015115}{10^6}<t_0<\frac{3015116}{10^6}=t_+,\qquad
  G_2(t_+)<M_2(23),\qquad G_3(t_+)<M_3(23).
\]
Indeed $G_4(t_-)<M_4(23)<G_4(t_+)$. Our comparison bounds the fifth moment of every input obeying all three lower cutoffs by $G_5(t_0)$. The spectrum proportional to $(t_0,1^{68})$ attains this value, and can be placed on a product basis. Substituting the two rational endpoints yields
\[
 \frac{1879}{10^5}<
 \max_{\rho:\ m_j\le M_j(23),\ j=2,3,4}\frac{m_5-M_5(23)}{M_5(23)}
 =\frac{G_5(t_0)}{M_5(23)}-1<\frac{1880}{10^5}.
\]
Equality requires saturation of the fourth-moment constraint and equality in each summand of the polynomial comparison. Its bracket is positive, so each $y_i$ equals $1$ or $t_0$. Since $\sum_i y_i=68+t_0$ and $t_0>1$, exactly one entry equals $t_0$. The maximizing spectrum is therefore unique. Under three strict cutoffs, $t\uparrow t_0$ gives the same supremum, which cannot be attained.

The last row of Table~II instead has
$1065/10^{12}<m_5-M_5(23)<1066/10^{12}$.
The arithmetic suite checks both printed tables and the interval endpoints in the TeX sources. The uniqueness argument in this paragraph and the strict-cutoff limit are paper proofs.